\documentclass{article}
\usepackage{graphicx} % Required for inserting images

\usepackage{pre}

\crefname{claim}{Claim}{claims}
\Crefname{claim}{Claim}{Claims}

\title{The Source of the Power and Limitations of QAC$^0$}

\def\ANON{0} % 1 hides authors names and acknowledgements
\def\COMM{0} % 1 enables comments 
\ifnum\ANON=1
\author{
  Anonymous Authors.
}
\else
\author{
  Lucas Gretta \thanks{University of California at Berkeley. \ Email: \url{lucas_gretta@berkeley.edu}. \ Supported by NSF Award CCF-2231095.}
  \and
  Malvika Raj Joshi\thanks{University of California at Berkeley. \ Email: \url{malvika@berkeley.edu}. \ Supported by NSF grant 2311733 and DOE grant DE-SC0024124.}
 }
\fi
\date{}

\ifnum\COMM=1
\newcommand{\malvika}[1]{\textcolor{purple}{[\textbf{Malvika:} {#1}]}}
\newcommand{\luke}[1]{\textcolor{blue}{[\textbf{Luke:} {#1}]}}

\newcommand{\gpt}[1]{\textcolor{orange}{[\textbf{GPT:} {#1}]}}
\newcommand{\todomal}[1]{\todo[linecolor=Plum,backgroundcolor=Plum!25,bordercolor=Plum]{\textbf{@mal todo}: #1}}
\newcommand{\todoluke}[1]{\todo[linecolor=blue,backgroundcolor=blue!25,bordercolor=blue]{\textbf{@luke todo}:#1}}
\newcommand{\todomeghal}[1]{\todo[linecolor=red,backgroundcolor=red!25,bordercolor=red]{\textbf{@meghal todo} #1}}
\newcommand{\todoany}[1]{\todo[linecolor=orange,backgroundcolor=orange!25,bordercolor=orange]{\textbf{todo @plz do}: #1}}
\else
\newcommand{\malvika}[1]{}
\newcommand{\luke}[1]{}
\newcommand{\meghal}[1]{}
\newcommand{\gpt}[1]{}
\newcommand{\todomal}[1]{}
\newcommand{\todoluke}[1]{}
\newcommand{\todomeghal}[1]{}
\newcommand{\todoany}[1]{}
\fi

\begin{document}

\maketitle
\ifnum\ANON=1
\PackageWarningNoLine{Global}{Note anonymous mode}
\ifnum\COMM=1
\textcolor{red}{\textbf{Warning:}{ Comments are enabled in anonymous mode}}
\fi
\fi
\ifnum\COMM=1
\PackageWarningNoLine{Global}{Note comments are enabled}
\fi

\begin{abstract}
OpenAI recently proved that $\PARITY \not \in \QAC^0$. Although they left it as an implicit bound, their proof yields a $\Omega(\log \log \log n)$ lower bound for parity for both $\QACZ$ and $\QACZ[\qram]$ (i.e. an Indexing oracle) with polynomially many ancilla. Their results can be extended to provide stronger additional consequences, but still leave several puzzling questions about $\QAC^0$ unaddressed.

We present some new independent results that both strengthen OAI's lower bound and highlight the gaps in the understanding of $\QAC$. Specifically, our new results show:

\begin{enumerate}
    \item Any $O(1)$-depth $\QAC$ circuit can be compressed so that its ancilla count is polynomial in its size (number of \emph{multi-qubit} gates), while exactly preserving the induced channel on any designated set of target registers.
    This means that even with arbitrarily large quantum advice, i.e. $\QACZ/\infty$, any non-negligible correlation with  $\PARITY$ is impossible in $O(1)$ depth using only $\poly(n)$ multi-qubit gates. Note, OAI's proof only rules out $\poly(n)$-qubit advice. 
    \item Pseudorandomness is not achievable in $\QAC^0$. In fact, both classical PRGs and their quantum analogues, (strong) pseudo-random unitaries, are equivalent to $\FANOUT$ (under their respective cryptographic assumptions). In contrast, weak PRUs, which do not provide security against inverse queries, are known to be in $\QACZ$.  
    \item For any fixed index state $\ket{\eta}$, the map implementing coherent indexing, $\ket{\psi}  \mapsto \qram \ket{\psi} \ket{\eta}$ can be performed \emph{cleanly} in $\QACZ$. Naively, this requires uncomputing one-hot-vectors, which is equivalent to indexing. OAI's proof already rules out a black-box reduction from $\FANOUT$ to Indexing. This upper-bound adds severe limitations on any separation attempts between $\QACZ$ and $\QACZ[\qram]$ via state-synthesis. 
\end{enumerate}

We also provide a human explanation of the motivation and insights behind OAI's proof, showing that ``localization" is simply the Fourier tail bound of the corresponding input-preserving (dirty-computation) circuit. Finally, we rewrite the proof to explicitly show the tail bound and isolate where it loses the crucial structure needed for a sharper bound.
\end{abstract}
\tableofcontents

\section{Introduction}
%Over the past couple of decades, theorists have wondered how powerful shallow quantum circuits are.

A central question in quantum circuit complexity, proposed by \cite{moore1999qac0} in 1999 was whether $\PARITY$ is computable by constant depth, polynomial ancilla, quantum circuits ($\QAC^0$) consisting of reversible-$\AND$ gates (generalized Toffoli) and single-qubit unitaries. 
Classically, complexity theorists have used $\PARITY$ as a prototypical ``hard function'' which demonstrates the limitations of shallow classical circuits ($\AC^0$) \cite{hastad1986switch,Ajtai83,FSS84,razborov1987lower,smolensky1987algebraic,lmn1993ac0,tal2017fourierac0}. 

In some ways, the circuit complexity of  $\PARITY$ is even more significant to quantum circuits than its position in the classical hierarchy \cite{moore1999qac0,green2002acc,hoyer2005fanout}. Moore originally established the equivalence between computing $\PARITY$ and $\FANOUT$, i.e. a map $\ket{b} \ket{0^n} \mapsto \ket{b} \ket{b^n}$. $\ACZ$ circuits get this operation for free, leaving the possibility that these quantum circuits may not be able to simulate (even approximately) their classical counterparts.

This may raise the question of whether $\ACZ$ is the right classical analog for $\QACZ$, instead of something that respects the reversible nature of quantum circuits. We can compare $\QACZ$ to classical reversible circuits, which are obtained by turning every $\ACZ$ gate into a reversible one. This results in a  ``purely classical'' version of $\QACZ$ \cite{rosenthal2021qac0}, which consists of only generalized Toffoli and NOT gates. Unlike $\QNC^0$ (bounded-width circuits), these classical reversible circuits do not have bounded light-cones, just as $\QACZ$. However, their power is limited by reversibility, and they do not gain any additional power by using more than $O(2^d n)$ gates in depth $d$, and therefore cannot implement Parity or Fanout in $o(\log n)$ depth. In contrast, $\QACZ$ demonstrates similar properties as $\ACZ$, where sufficiently large size allows it to implemented Parity. Rosenthal's landmark paper on $\QACZ$ \cite{rosenthal2021qac0}, established a $O(1)$ depth, exponential size $\QAC$ circuit for approximating parity as well as general size-depth upper bounds matching the known ones for $\ACZ$. Rosenthal's upper bounds were later made exact by \cite{grier2026tc0} while retaining the asymptotic complexity.

One could also question whether allowing wide Toffoli gates (non-Clifford), rather than $\FANOUT$ (Clifford), is a natural choice. We remark that the hardness of $\FANOUT$ is not simply about implementing an isolated instance of it or preparing a single Cat. The hardness comes from continuing to support the entire gateset (which usually involves another non-Clifford operation for universality) on the \emph{same qubits} that were previously entangled by a $\FANOUT$. \cite{hoyer2005fanout} showed that one can approximate Toffoli gates in $O(1)$ depth using  $\poly(n)$ gates from a finite gateset consisting of $\FANOUT$, single-qubit Cliffords and one other single qubit non-Clifford single gate ($\QNC^0_f = \QACZF$ \cite{hoyer2005fanout,takahashi2012collapse}). Therefore, circuits with $\FANOUT$ as the source of nonlocality were already known to be powerful and the question was whether the seemingly weaker wide Toffoli gates provided the same power. 

$\QAC$ is powerful enough that proving lower bounds requires interesting techniques going beyond light-cone arguments, while also not having any known intimidating proof barriers. Augmenting $\QAC$ or $\QNC$ with $\PARITY$ (and hence $\FANOUT$), turns out to be equivalent to the class $\QACZF = \mathsf{QTC}^0 \supseteq \mathsf{TC}^0$ \cite{grier2024threshold,hoyer2005fanout}, which already inherits the Razborov--Rudich natural proof barriers for $\TC^0$ \cite{razborov1987lower}. 

%On the other hand, restricting the size of Toffoli gates in $\QAC$ results in lightcone arguments sufficing for lower bounds, which are not so interesting.
%In particular, the $\PARITY$ map $\ket{x} \ket{b} \mapsto \ket{x} \ket{b \oplus x_1 \oplus x_2 \dots x_n}$ is exactly the Hadamard conjugate to the $\FANOUT$ map, $\ket{b} \ket{x} \mapsto \ket{b} \ket{x_1 \oplus b, x_2 \oplus b \dots}$. This equivalence also holds for the restricted-fanout 

A series of results have demonstrated that the complexity of $\PARITY$ dictates the complexity of many other quantum primitives as well as classical functions. These include, but are not limited to, modular arithmetic, threshold gates, the quantum Fourier transform, nekomata preparation, majority, certain symmetric functions, and Dicke states \cite{cleandicke2026,gretta2026polylogarithmicweightdickestatesqac0,hoyer2005fanout,takahashi2012collapse,grier2024threshold,grier2026tc0, gretta2026fourier,gretta2026shor, rosenthal2021qac0, moore1999qac0, xu2026fanoutcomplexitysymmetricboolean}.

%\malvika{I want to include why "Fanout" is not actually not "easier" to implement irl than toffoli (if you allow both fanout and the gates needed for universal computation on the same qubits you get toffoli}
%\luke{Maybe include the diagram (nested circles)}

\paragraph{Our results.}
%Since ``classical'' $\QACZ$ circuits are equivalent to bounded fanout $\ACZ$, it does not matter whether these circuits are given polynomially or exponentially many ancilla, the circuit will only use a polynomial number. Conversely, 
As previously mentioned, $\QAC$ can compute $\PARITY$ using exponentially many ancillae \cite{rosenthal2021qac0,grier2026tc0}. This may lead one to believe that quantumly it is the number of ancilla (in conjunction with the depth) which determines the power of a $\QAC$ circuit \cite{rosenthal2023quantum, anshu2025computational}. This is one reason that $\QACZ$ is defined to have polynomial \emph{ancilla}, rather than polynomial \emph{size}. Here we show that, in fact, it is the size of $\QACZ$ circuits that give them their power. Specifically, any $\QACZ$ circuit with size $s$ and unlimited ancilla, can be simulated by a $\QACZ$ circuit with size $s + \poly_d(s)$ and $\poly_d(s)$ ancilla. This also extends in presence of arbitrary advice, as well as for state-construction problems, since our simulation preserves the entire channel on a set of designated registers input registers.

Our second result, extends the class of ``fanout-complete'' problems to include certain classical and quantum pseudorandomness primitives: polynomial-stretch PRGs, and strong PRUs. Finally, we show that $\QAC$ admits a \emph{clean} implementation of the indexing map on any fixed address state (not necessarily classical). This highlights the difficult in attempting to separate Indexing from $\QACZ$ via state construction tasks. These results are summarized in \cref{sec:results}. 

\paragraph{Resolution of $\PARITY \not \in \QACZ$.} This question was recently resolved by OpenAI who proved the following bound that they called ``Product projector localization" \cite{oai}. 

\getkeytheorem{oai-qac-thm}
Here $n$ refers to total qubits, without any input/ancilla distinction. Observe if $U$ were $\FANOUT_t$, $\lambda_d(n,t)$ would be $1$ and therefore any bound making $\lambda_d(n,t) < 1$ establishes a lower-bound against Parity/Fanout. In particular, OAI's proof shows that $\PARITY \not \in \QACZ/\qpoly(o(\log \log \log n), \poly(n))$, where $\QAC/\qpoly$ allows an arbitrary ancilla starting state, not necessarily product (quantum advice). Our compression theorem further strengthens this to the same lower bound even under arbitrarily large advice, as long as the \emph{size}, i.e, the number of multi-qubit gates, remains polynomial. Although this polynomial grows with depth, it is sharp enough to preserve the asymptotic depth lower bound, giving, 
$$\PARITY \not \in \QACZ/\infty(o(\log \log \log n), \poly(n)).$$ 

At this point there are several expositions of OAI's localization proof in multiple formats online, including \cite{kintali2026parity,gao2026parity} and also an extension of it to $\ACZ \not \in \QACZ$ \cite{sun2026mathsfac0notsubseteqmathsfbqac0mathsfqpolysublineardegree}. However, neither OAI's original proof nor the existing exposition interpret this ``localization" quantity, or address what the missing piece identified by OAI's proof was. Along with sharing our new results, we also aim to answer these questions by providing some human insights behind the techniques used by OAI. 

\paragraph{What is ``localization" and why?} First, we clarify that ``localization" is not a new concept. It is simply an AI term for the Fourier tail of the circuit, re-written in a different (dual) form. This re-written form, as hamming weight concentration, is also not a new quantity. Following \cite{anshu2023},  hamming weight concentration provided a promising route to control the error in low-degree approximations of $\QACZ$ gates, which would propagate the Fourier tails for another layer. This has indeed been a strategy attempted by humans to establish $\PARITY \not \in \QACZ$. Nevertheless, even with these ingredients known, the best general depth lower-bound for $\QACZ$, before OAI's result, were only slightly-superliner \cite{anshu2025computational,dong2025linearsizeqac0channelslearning}. In \cref{sec:blackbox}, we share some counter-examples to show that many natural attempts to carry out this strategy, including our own, were doomed to fail. The novelty in OAI's proof lies in how they bypass these barriers, by using just enough structure to allow them to close their induction. To make the discussion concrete, we re-write OAI's proof to isolate this exact new step in \cref{sec:oaiproof}. 

Our motivation for attempting to bound Hamming concentration was to use it as a proxy for an approximate notion of ``read" (\cref{sec:polyapprox}). The key distinction between a local Hamiltonian and a ``low read" hamiltonian is an additional bound on the interaction strength \cite{anshu2023}. For bounded depth-width, this is supplied by light-cone size. However, there is another concrete notation that applies to classical reversible circuits, which, like $\QACZ$, permit large light-cones and this is the property of ``low read". $O(1)$-depth Classical reversible circuits are equivalent to $O(1)$-depth $O(1)$-read $\ACZ$ circuits. $\QACZ$ certainly has at least $\polylog(n)$-read, but no existing upper bounds provide evidence of any higher read. We hoped to capture the property that $\QACZ$ have approximately polylogarithmic read using a threshold concentration resembling a Finner/MGF bound. However, our attempt to formalize read through something that is essentially still Fourier concentration was also killed by the counter-examples from \cref{sec:blackbox}.

OAI's proof does not use formalize or use this ``read" structure and employs a more direct strategy, via the duality between Hamming-concentration and Fourier tails under Hadamard conjugations. This duality is a generalization of the Fanout-Parity duality  \cite{moore1999qac0} and follows from the results of \cite{gretta2026fourier} (see \cref{sec:influence}). The tails at a level $k$ can be bounded by an approximation of only a slightly lower degree \cite{anshu2023}. Using this, OAI's proof performs an induction in decreasing order of these Fourier levels, to control the approximation error at the current level through the dual bound obtained from the \emph{higher} level tails. Unfortunately, OAI's proof also demonstrates that this threshold concentration is not a good enough proxy for ``read", as we were hoping for. The key in bypassing the counterexamples is that their proof crucially uses on the tails of \emph{both} the depth $d-1$ circuit obtained by peeling off a layer from either end (simply using the inverse isn't enough: \cref{sec:missingoai}).  The same proof extends to tail bounds for $\QACZ[\qram]$. Here $\qram$ is a coherent gate for the Indexing function, which is a canonical example of low degree but high ``read". This rules out any black-box reduction from $\FANOUT$ to $\qram$.  
This, combined with the counter examples we've shared with \cref{sec:blackbox} leads us to conclude that identifying the correct notion of read requires formalizing a genuinely new structure that goes beyond any repackaging of low-degree/Fourier tails. 

\subsection{Our new results}\label{sec:results}
In prior works, ancilla count has commonly been used as the measure of computational resources of a $\QAC$ circuit. Here we show that the number of multi-qubit gates bounds a circuits power. Essentially, it does not matter how many ancilla a circuit is given if the number of multi-qubit gates permitted is sufficiently bounded.

\getkeytheorem{AncillaCompression}

We prove this theorem in \cref{sec:ancilla}. Thus $\QACZ/\infty = \QACZ/\qpoly$, where $\QAC^0_{\infty}$ refers to the constant-depth circuit class with access to polynomially many multi-qubit Toffolis and arbitrarily many single-qubit unitaries.

As a consequence, OAI's $\PARITY$ lower bound also extends to arbitrarily large ancilla advice states. 
\begin{corollary}[of \cite{oai} and \cref{thm:sizecompr}]
   $\PARITY \not \in \QAC/\infty(o(\log \log \log n), \poly(n))$ 
\end{corollary}

We also prove fanout-completeness of some classical and quantum pseudo-random primitives in \cref{sec:pseudo}, and hence that they are not achievable in $\QACZ$.

\getkeytheorem{NoPRG}

\getkeytheorem{NoStrongPRU}

Finally, we show upper bounds for certain implementing the indexing map over restricted subspaces, which in general is not known to be in $\QACZ$ or not.

\getkeytheorem{IndexingMain}

We note that the clean computation of this map is critical to making the above result non-trivial, since indexing can be performed in $\QACZ$ after computing a one-hot encoding of the address. However, un-computing this one-hot encoding, i.e., turning a one-hot address into a binary one, is equivalent to indexing. We prove this theorem in \cref{sec:indexupper} and also extend it to mixed address registers.  

\subsection{Acknowledgments and separation of AI contribution.} We are grateful for discussions with Avishay Tal and Meghal Gupta which influenced many ideas in this manuscript. Everything here written by the authors and all the insights came from us. Below we separate our (authors) and AI's intellectual contributions. 
\begin{enumerate}
    \item  OAI's original localization proof was AI-generated. \cref{sec:oaiproof} is our rewritten version of this proof intended for human-readability (Sec 2-5 in \cite{oai}). All the explanations, abstractions and simplification presented there came entirely from us. We used GPT Sol and Astra in addition to human verification, to solve recurrences and check the correctness of our re-written version. Sections 6-7 of OAI's manuscript appears to re-prove known connections to Parity and other problems and we have not included those arguments here.
    \item  Our interpretation of the approach and its connection to read are based on our own insights from prior attempts at this problem with Meghal Gupta and Avishay Tal. In particular, \cref{sec:influence} which explains the relevance of OAI's bounded quantity to parity/influence is based on our own work with other humans. 
    \item The observations regarding black-box approaches and their limitations are also our own and were primarily based on a list of counter-examples we developed with Meghal Gupta. We also asked GPT to generate some additional ones to verify our intuition. In particular, the construction witnessing Example 4 in \cref{sec:missingoai} was entirely generated, verified and fine-tuned to our liking by GPT Astra Pro. 
    \item  The pseudorandomness-to-fanout reductions from \cref{sec:pseudo} were identified by us before using LLMs. We used Sol and Astra to correctly formalize the definitions of the pseudo-random objects. 
    \item The initial proofs and main ideas for the ancilla-compression bound and \cref{sec:ancilla} and the indexing upper bounds came from us. We had several conversations with GPT while writing them up formally that helped us refine them.
\end{enumerate}
The remaining proofs are either immediate consequences of existing results which we attributed, or our own observations.  

\subsection{Notation and preliminaries}

For a more thorough treatment of this model and the different computational tasks we refer the reader to \cite{rosenthal2021qac0} for the product and normal form, \cite{grier2024threshold} for the bounded-error classes and \cite{gretta2026fourier} for the treatment of real-valued boolean functions and associated observables. Below we summarize the relevant conventions. We will use $\QACZ$ to refer to several tasks, not limited to just classical decision problems and clarify wherever necessary.

\begin{enumerate}
    \item  The gateset of $\QACZ$ consists of arbitrary single-qubit and $\poly(n)$ width Toffoli (Reversible AND) gates. 

    \item  We will use the notation $\QAC(d,m(n))$ to refer to depth $d$ circuits using $m(n)$ ancillae. Generally the parameter $n$ wrt to which the size/ancilla count is measured is the number of coordinates in the context of boolean functions and the number of targets in the context of state preparations. 

    \item When referring to a boolean function $f \in \QAC(d,m)$, we allow $f$ to be real-valued, i.e, $\bin^n \to [-1,1]$. This lets us include average-case error in our model and therefore argue stronger lower bounds. This is distinct from the bounded-error ($\mathsf{BQAC}$) which requires a constant success guarantee in the worst case.  

    \item The \emph{size} of a $\QACZ$ circuit is the number of multi-qubit gates (single-qubit unitaries are free) and both size and depth is preserved under the transformation of a $\QACZ$ into its normal form described in \cite{rosenthal2021qac0}. The normal form of a $\QACZ$ consists of $d$ layers of multi-qubit gates where each one is a reflection about a product state, and a single layer of single-qubit unitaries at the end.  

    \item By default all the ancilla registers start in a product state, however the bounds we discuss also apply to arbitrary ancilla starting states (quantum advice). To capture this, we will use $\QACZ/\qpoly$ to refer to these circuits and $\QACZ/\infty$ to refer to \emph{polynomial size} circuit but with arbitrarily large ancilla advice. Note in the case of polynomial ancillae, the size is also bounded by polynomial due to reversibility.   
\end{enumerate}

\section{Power of \texorpdfstring{$\QACZ$}{QAC0} comes from size, not ancillae}\label{sec:ancilla}

When initially introduced, $\QAC$ was parameterized by the number of ancillae, not the number of multi-qubit gates \cite{moore1999qac0}.
There has been some discussion over which is the right resource to count. For classical $\ACZ$ circuits there is no notion of ancillae and its size is given by the number of multi-bit gates (not gates are free). In classical \emph{reversible} circuits, which do use ancilla for extra space, the notions of size and ancilla are asymptotically equivalent, since a gate containing more than one ``fresh" can always be simplified. 

Due to reversibility, the number of ancillae limit the size of the circuit but a fixed number of number of multi-qubit gates can still allow an arbitrarily large ancilla register \cite{rosenthal2023quantum}. Certain quantities are conjectured to depend directly on size, e.g. Conjecture~1 in \cite{nadimpalli2024pauli}. 
Nevertheless, general depth lower-bounds, such as \cite{nadimpalli2024pauli,anshu2025computational}  as well as \cite{oai}, all depend on the number of ancillae rather than size. In contrast, the lower-bounds that applied beyond the slightly-superlinear size (and ancilla) regime \cite{rosenthal2021qac0,pade2020depth2qaccircuitssimulate,fenner2025tightboundsdepth2qaccircuits,joshi2026improvedlowerboundsqac0} are independent of the ancilla count.

We will count the size of the circuit only in the number of multi-qubit gates, analogous to $\ACZ$. Then, the normal form of $\QACZ$ circuits (\cite{rosenthal2021qac0}) preserves this size and moves all single-qubit unitaries to a single layer the end \footnote{We warn the reader that GPT tends to include the single qubit unitaries towards the size, which defeats the purpose.}. For sake of this discussion, let $\QACZ_{\infty}$ be the class of $O(1)$ depth $\QACZ$ circuits with $\poly(n)$ size (multi-qubit gates) but arbitrarily many ancillae. 

Clearly, $\QACZ \subseteq \QACZ_\infty$, as $\QACZ$ it requires $m = \poly(n)$ ancillae and due to reversibility, a circuit cannot have more than $(n+m) \cdot d$ multi-qubit gates. Therefore lower bounds that depend on $m$ rather than size, are generally weaker. Below we show that the ancillae do not supply more power and can always be compressed into a circuit of the same asymptotic depth that uses $\poly_d(s)$ ancillas. Thus, the seemingly more powerful class $\QACZ_\infty$ is actually equivalent to $\QACZ$. Furthermore, this equivalence also holds under the presence of \emph{advice}, and we show an arbitrarily large advice state can be compressed to one only on $\poly_d(s)$ qubits while preserving the output state, making $\QACZ/\infty = \QACZ/\mathrm{\qpoly}$.  Note, this compression holds for preserving the induced channel any designated registers, not just boolean functions.  

%Here, we show that the two resource types are polynomially equivalent under $\QACZ$ reductions at constant depth. In particular, the number of ancillae, input qubits, and depth directly bound the number of multi-qubit gates, so we show that $\QAC$ circuits which use many more ancillae than gates can be compressed while preserving functionality.

The key will be the following primitive from the state synthesis toolkit toolkit of \cite{gretta2026qac0preparelogarithmicqubitstate}. 

\begin{lemma}[Any one-hot state in $\QACZ$: Lemma~4.1 \cite{gretta2026qac0preparelogarithmicqubitstate}]\label{lem:anyonehot}
There are global constants $d_0, c_0 > 1$, such that for any $n$-qubit state of form $\ket{\psi} := \sum_{j \in [n]} \alpha_j \ket{e_j}$ where $\alpha_j \in \mathbb{C}$, there is a $d_0$-depth $\QACZ$ circuit using $m = n^{c_0}$ ancillae, such that $C \ket{0^n} \ket{0^m} = \ket{\psi} \ket{0^m}$.
\end{lemma}
\noindent As stated \cite{gretta2026qac0preparelogarithmicqubitstate} assumes that $\alpha_j$ is positive and real, however, one can trivially extend to the general case by first preparing $\ket{\psi'} := \sum_{j} \vlr{\alpha_j} \ket{e_j}$ and then applying a layer of single-qubit phase gates $\bigotimes_{j} \operatorname{diag}(1,e^{i\phi_j})$ where $\alpha_j = |\alpha_j| e^{i\phi_j}$. 

Then, this immediately lets us compress a reflection that is invariant under a given ancilla subspace to one that uses ancilla polynomial in the dimension of the subspace via one-hot encoding.
\begin{corollary}[Encoded reflections]\label{cl:encodedrefl}
Let $\clr{\ket{\nu_j}}_{j=1}^r$ be an orthonormal basis for a
$r$-dimensional subspace $\calS$ of an $m$-qubit Hilbert space.
For $j \in [r]$, let $e_j := 0^{j-1}10^{r-j}$, and define the
isometry $V:\calS \to (\mathbb{C}^2)^{\otimes r}$,
$$V := \sum_{j \in [r]} \ketbra{e_j}{\nu_j}.$$
For any state $\ket{\mu} \in \calS$, let $C$ be the circuit for preparing $\ket{w} := V \ket{\mu}$ from \cref{lem:anyonehot} and $m_r := r^{c_0}$. 

Then for any reflection $U = I  - 2\kb{\mu}_A \otimes \Pi_B$ where  $\Pi_B$ is an arbitrary projector on $\mathcal{H}_B$, the unitary $U' := C (I - 2\kb{0^{r+m_r}}_{A'} \otimes \Pi_B) C^\dag$ satisfies, for every state $\rho_{AB}$ with $\mathrm{supp}\left(\rho_{AB}\right) \subseteq S \otimes \mathcal{H}_B$, 
$$\tr_{A} U \rho_{AB} U  = \tr_{A'} U' \rho' \otimes \kb{0^{m_r}}_Y U'$$
where $Y \subseteq A'$ and $\rho' = V \rho_{AB} V^\dag$. 
\end{corollary}
\begin{proof}
Since $C$ is a clean preparation, 
\begin{align}
 \bra{0^{m_r}}_Y U' \ket{0^{m_r}}_{Y} &:= \bra{0^{m_r}} C_Y (I - 2\kb{0^{r+m_r}}_{A'} \otimes \Pi_B) C^\dag \ket{0^{m_r}}_Y  \\
    &=  I - 2\kb{w}  \otimes \Pi_B.
%    &=  V U V^\dag
\end{align}
Since $\calS$ is invariant under $U$ and $V^\dag V$ acts as identity on it,  
\begin{align}
    \tr_{A'} U' \rho' \otimes \kb{0^{m_r}}_Y U' &=  \tr_{A'\setminus Y} (V U V^\dag) \rho' (V U V^\dag)  \\
    &= \tr_{A' \setminus Y} V U \rho_{AB} U V^\dag \\
    &= \tr_{A} U \rho_{AB} U.
\end{align}
\end{proof}

We will use these encoded reflections to prove our ancilla compression argument.
Below we will refer to the \emph{channel} computed by a circuit $C_{T,A}$ on a designated set of qubits $T$ given a fixed arbitrary ancilla starting state $\sigma_A$ (advice) on $A$. Formally, the channel is given by,  $\cal{E}_{C,\sigma}(\rho) := \tr_{A} \left(C \left(\rho_T \otimes \sigma_A \right) C^\dag\right)$.  

\begin{theorem}[note={Ancilla compression},restate=AncillaCompression]\label{thm:sizecompr}
Let $C$ be a depth $d$ $\QAC$ circuit with $n$ designated target registers $T$, $s=s(n)$ multi-qubit gates and an arbitrary ancilla starting state $\sigma_A$, that implements the $n$-qubit quantum channel $\cal{E} = \cal{E}_{C,\sigma}$ on $T$. Then, 
\begin{enumerate}
    \item There is a depth $d' = O(d)$ $\QAC$ circuit $C'_{T,A'}$ using $m' := |A'| \leq  \poly(d) \lr{1 + \frac{s}{d}}^d$ ancillae starting in some pure state $\ket{\eta'}$ and $s' \leq s + m' d'$ multi-qubit gates, that also implements $\cal{E}$ on $T$.
    \item Furthermore, if $\sigma_A$ was a pure product state, then $\sigma'$ is also a pure product state.
\end{enumerate}
\end{theorem}
\begin{proof}
We will work in Rosenthal's normal form \cite[Proposition~3.1.2]{rosenthal2023quantum} where all single qubit unitaries are moved to the end and each intermediate gate is a reflection about a product state. 
Thus, we can apply the same single qubit unitaries on $T$ in $C'$ and focus only on the intermediate layers. We will first prove (1) to illustrate the main idea then (2) will follow by a small modification. 

\paragraph{Proof of 1.} Let $s_\ell$ be the number of multi-qubit gates at layer $\ell \in [d]$, so that $s = \sum_{\ell\in[d]} s_\ell$. For each gate $i \in [s_\ell]$, let $Q_i$ be the set of qubits belonging to it, so that the gate is given by $(I - 2\kb{\vth\id{\ell}_{Q_i}}$). Partition the ancillae $A$ according to the \emph{set of gates} they belong to, resulting in $k$ groups $A_1,\ldots,A_k$ where,  
\begin{align}
    k\leq\prod_{\ell=1}^d(s_\ell+1) \leq\lr{1+\frac{s}{d}}^d 
\end{align}
\noindent For each $j \in [k]$, define,
\begin{align}
    \calS_j:=\spn\clr{\ket{\vth\id{\ell}_{A_j}}}_{\ell \in [d]} \quad \text{ and }  \quad r_j:=\dim\calS_j
\end{align}
and note $r_j \leq d$. Now choose any orthonormal basis $\clr{\ket{\nu_{j,i}}}_{i=1}^{r_j}$ of $\calS_j$ and encode it into an $r_j$-qubit register $B_j$ via the operator,
\begin{align}
    V_j:=\sum_{i \in [r_j]}\ket{e_i}_{B_j} \bra{\nu_{j,i}}_{A_n}
\end{align} 
Let $C_{\ell,j}$ be the clean preparation circuit for \cref{cl:encodedrefl} $\ket{w_{j,\ell}}:=V_j\ket{\vth\id{\ell}_{A_j}}$ that uses a $q_j=\poly(r_j)$ ancilla register $Y_j$ to prepared it on ann $r_j$-qubit register $B_j$. Let $C_\ell = \bigotimes_{j \in [k]} C_{\ell,j}$, where we set $C_{\ell,j} = I$ if no layer $\ell$ gate contains $A_j$. Then, for each level $\ell$, let $C_\ell:=\bigotimes_j C_{\ell,j}$, and we replace the original layer $\ell$ by the circuit,
\begin{align}
    \mathcal{L}_{\ell} := C_\ell \prod_{i} \lr{I - 2\kb{\vth\id{\ell}_{T \cap Q_i}} \bigotimes_{j : A_j \subseteq Q_i} \kb{0^{r_j+q_j}}_{B_j,Y_j}} C_\ell^\dag 
\end{align}
The resulting circuit consists of registers $T$, $B := \cup_{j} B_j$, $Y := \cup_j Y_j$. It suffices to argue that this correctly implements the channel with a mixed starting state $\eta_{B} \otimes \kb{0^{|Y|}}_Y$. Then, we can purify $\sigma'_B$ with an additional $|B|$ qubit register $B'$ to obtain a pure staring state $\ket{\eta'}_{BB'}$. Since each $\mathcal{L}$ has depth $2d_0 + 1$, total depth is still $O(d)$ and the number of gates is $s' \leq s + m' d'$, where the number of ancilla $m'$ is  
\begin{align}
    m'=\sum_j(2r_j+q_j)
       \leq k\,\poly(d)
       \leq \poly(d)\lr{1+\frac{s}{d}}^d.
\end{align}
We will show correctness via a hybrid argument. Let $\eta\id{0} = \sigma$ and $\calL\id{0}_\ell = L_{\ell}$ be the original layer and $A\id{0}$ be the original set of ancillae. For each $j$, $C\id{j} = \prod_{\ell \in [d]} \calL\id{j}$. 
Construct the hybrids for $j \in [k]$ as follows: if $A_j$ does not belong to a gate in $L_{\ell}$, set $\calL\id{j} := \calL\id{j-1}$. Otherwise, $\calL\id{j-1}_{\ell}$ can be decomposed as $U \otimes R$ where $R$ acts outside $A_j$ and $U = I - 2\kb{\vth^{\ell}_{A_j}} \otimes \Pi$ for some projector $\Pi$ . Set $\calL\id{j}_{\ell} =  C_{i,\ell} (I - 2\kb{0^{r_j+q_j}} \otimes \Pi) C_{\ell,j}^\dag \otimes R$. Then, $C\id{k} = C'$ and we take $\sigma'_B =\sigma\id{k}$.

Observe that $\calS_j$ is invariant under each $\calL\id{j}_{\ell}$ and let  $P_{j} := V^\dag_j V$ be the projector onto $\calS_j$. 
Define the two diagonal components of $\sigma\id{j-1}$ as,
\begin{align}
    \eta_1  &:= P_j \sigma\id{j-1} P_j   \\
    \eta_0 &= (I - P_j) \sigma^{(j-1)} (I-P_j)
\end{align}
and note that every gate containing $A_j$ as identity on the $\eta_0$ component. Then,
\begin{align}
    \sigma_{A\id{j}} := V_j \eta_1 V_j^\dag \otimes \kb{0^{q_j}} + \tr_{A_j} \eta_0 \otimes \kb{0^{r_j+q_j}}
\end{align}
Therefore, applying \cref{cl:encodedrefl} on $\eta_1$ and each $\calL\id{j}$, on every input state $\rho_T$,
\begin{align}
    \tr_{A_j} C\id{j-1} \rho_T \otimes \sigma\id{j-1} (C\id{j-1})^\dag &= \tr_{A_j} C\id{j-1} \rho_T \otimes (\eta_0 + \eta_1) (C\id{j-1})^\dag \\
    &= \tr_{B_j,Y_j} C\id{j} \left(\rho_T \otimes \sigma\id{j}\right) (C\id{j})^\dag.
\end{align}

\paragraph{Proof of 2.} Let $\ket{\vth\id{0}_A}$ be the starting state. We will use the same approach, but extend $\calS_j:=\spn\clr{\ket{\vth\id{\ell}_{A_j}}}_{\ell =0}^d$ so that $r_j := \dim \calS_j \leq d+1$. The ancillae start in the product state $\ket{\eta'}_{B,Y} = \bigotimes_{j \in [k]} \ket{e_1}_{B_j} \otimes \ket{0^{|Y|}}_Y = \bigotimes_{j} V_j  \ket{\vth\id{0}_A}$. 
Since $\bigotimes_{j} \calS_j$ is invariant under every gate and contains $\ket{\vth\id{0}_A}$, the correctness follows from \cref{cl:encodedrefl}. 
\end{proof}

Recall we defined $\QACZ_{\infty}$ to consist of $\poly(n)$ multi-qubit gates and arbitrarily many ancillae starting in a product state and $\QACZ/\infty$  to consist of $\poly(n)$ multi-qubit gates with arbitrarily large and arbitrarily entangled ancilla state. 
The equivalence for $\QACZ$ directly follows.

\begin{corollary}[restate=SizeDep]
For any $\QACZ_{\infty}$ circuit $U$ with a set of $n$ designated registers $T$, there is a $\QACZ/\qpoly$ circuit that implements the equivalent $n$-qubit channel on $T$.
\end{corollary}

\begin{proof}
For $d=O(1)$ and $s=\poly(n)$, the lemma gives an equivalent
circuit with $d'=O(1)$, $m'=\poly(n)$, and $s'=\poly(n)$,
which is a $\QACZ$ circuit.
\end{proof}

\begin{corollary}
For any $\QACZ/{\infty}$ circuit $U$ with a set of $n$ designated registers $T$, there is a $\QACZ/\qpoly$ circuit that implements the equivalent $n$-qubit channel on $T$.
\end{corollary}
\section{Pseudo-randomness is equivalent to Fanout}\label{sec:pseudo}

In this section, we prove that $\QACZ$ cannot implement several key pseudorandom primitives. First we show that the stretch of a PRG directly translates to the size of the nekomata, and hence $\QACZ$ cannot implement PRGs.

\begin{theorem}[restate=NoPRG]
 No PRG
\[
    G_n:\{0,1\}^n\to\{0,1\}^{m(n)},
    \qquad m(n)\ge n^{1+\delta},
\]
for a constant $\delta>0$, is exactly computable in
$\mathsf{QAC}^0$ and secure against polynomial-size classical circuits.
\end{theorem}

\begin{proof}
Suppose such a generator $G$ exists. Define $f_j(x) := (-1)^{G_n(x)_j}$.
Pseudorandomness implies $|\mathbb E f_j|\le 1/2$ for every $j$
and $n$ sufficiently large. The Boolean Poincar\'e inequality gives
\[
\begin{aligned}
    \sum_{i=1}^n \mathbb E_x\,
        d_H\!\left(G_n(x),G_n(x\oplus e_i)\right)
    &= \sum_{j=1}^{m(n)} I(f_j) \\
    &\ge \sum_{j=1}^{m(n)}
        \left(1-(\mathbb E f_j)^2\right)
    \ge \frac{3m(n)}4.
\end{aligned}
\]
Hence some adjacent seeds $x,x'$ have outputs differing in
\[
    t\ge \frac{3m(n)}{4n}\gtrsim n^\delta
\]
coordinates.

Prepare $\frac{\ket{x}+\ket{x'}}{\sqrt{2}}$, in constant
depth (as the seeds differ in one bit), and apply the circuit
for $G_n$. Selecting the differing output coordinates and applying
fixed $X$ gates produces
\[
    \frac{|0^t\rangle|\alpha\rangle
          +|1^t\rangle|\beta\rangle}{\sqrt2}.
\]
This is a $t$-nekomata.

For any sufficiently large $N$, choose
$n=\lceil(4N/3)^{1/\delta}\rceil$ and designate $N$ of these
coordinates as targets, treating the rest as garbage.
We obtain an $N$-nekomata in constant depth and size
$\operatorname{poly}(N)$; all choices can be hardwired. 
By \cite{rosenthal2021qac0}, this simplies $\PARITY_N \in \QACZ$.
\end{proof}

It is known that $\QACZ$ contains weak pseudorandom unitaries \cite{foxman2025pru}, assuming subexponential post-quantum hardness of LWE. We show that a direct application of ~\cite{gretta2026fourier} proves that strong pseudorandom unitaries can be used to construct $\PARITY$ under $\QACZ$ reductions, and hence are not achievable in $\QACZ$ when the width is polynomially growing in the security parameter.

\begin{definition}[Strong Pseudorandom Unitaries, \cite{ananth2025}]

We say that $\{\mathcal{G}_\lambda\}_{\lambda \in \mathbb{N}}$ is a strong pseudorandom unitary if, for all $\lambda \in \mathbb{N}, \mathcal{G}_{\lambda} = \{G_k\}_{k \in \mathcal{K}_{\lambda}}$ is a set of $m(\lambda)$-qubit unitaries where $\mathcal{K}_\lambda$ denotes the key space, satisfying the following:

\begin{enumerate}
    \item \textbf{Efficient Computation:}
    There exists a $\poly(\lambda)$-time quantum algorithm that implements $G_k$ for all $k \in \mathcal{K}_{\lambda}$,

    \item \textbf{Indistinguishability from Haar:}
    For every quantum polynomial-time oracle adversary $\mathcal{A}$, there exists a negligible function
    $\negl$ such that, for all $\lambda \in \mathbb{N}$,
    \[
    \left|
        \Pr_{k \leftarrow \mathcal{K}_\lambda}
        \left[
            1 \leftarrow \mathcal{A}^{G_{k},\,G_{k}^{\dagger}}
            (1^\lambda)
        \right]
        -
        \Pr_{\mathcal{U} \leftarrow \mu_{m(\lambda)}}
        \left[
            1 \leftarrow \mathcal{A}^{\mathcal{U},\,\mathcal{U}^\dagger}(1^\lambda)
        \right]
    \right|
    \leq \negl(\lambda).
    \]
\end{enumerate}

\end{definition}

\begin{theorem}[restate=NoStrongPRU]
No strong pseudorandom unitary family with $m(\lambda) \geq \lambda^\delta$ for a constant $\delta > 0$ has
$\mathsf{QAC}^0$ implementations. 
\end{theorem}

\begin{proof}
Suppose such a family $\mathcal{F}$ exists. Fix $\lambda$, set $N := m(\lambda)$, and let $n := \lfloor \sqrt{N} \rfloor$. Consider $\mathcal{F}$'s elements which act on $N$-qubits. We will describe a $\QACZ$ circuit that produces a state with high felinity, and hence via \cite{gretta2026fourier}, constructs $\PARITY \in \QACZ$.

Let $a$ be an ancilla qubit. Prepare $|+\rangle_a|0^N\rangle$, via a Hadamard, apply $U$ to the data,
then $\mathrm{CZ}_{a,1}$, then $U^\dagger$ to the data.
This prepares the state
\[
  |\Phi_U\rangle
  =
  \frac{|0\rangle_a|0^N\rangle
        +|1\rangle_a U^\dagger Z_1U|0^N\rangle}{\sqrt{2}}.
\]

We partition the data into $n$ blocks of $n$ qubits, discarding the excess, and compute
the OR of each block into a fresh output qubit, in parallel in $\mathsf{QAC}^0$.
Let $\rho_U$ be the reduced state of the $n$ output qubits.
The first branch of $\ket{\Phi_U}$ gives
\[
  \langle 0^n|\rho_U|0^n\rangle \ge \frac12.
\]

For Haar-random $U$, the standard second-moment identity,
with $D=2^N$, gives
\[
  \mathbb E_U
  \bigl|\langle x|U^\dagger Z_1U|0^N\rangle\bigr|^2
  =\frac{D}{D^2-1}.
\]

when $x \neq 0^N$. Exactly $2^N(1 - 2^{-n})^n$ strings have every block nonzero. Therefore
\[
  \mathbb E_U\langle 1^n|\rho_U|1^n\rangle
  =
  \frac{D^2}{2(D^2-1)}(1-2^{-n})^n
  =
  \frac12-o(1).
\]
Testing whether the output is $1^n$ takes polynomial time
and uses one query each to $U$ and $U^\dagger$.
Strong pseudorandomness therefore implies that, for every
sufficiently large $n$, some key $k_n$ satisfies
\[
  \langle 0^n|\rho_{U_{k_n}}|0^n\rangle\ge\frac{1}{2},
  \qquad
  \langle 1^n|\rho_{U_{k_n}}|1^n\rangle\ge\frac{1}{2} - o(1).
\]

Fix such a $k_n$. This prepares $\rho_{U_{k_n}}$ in constant
depth using $\operatorname{poly}(N)=\operatorname{poly}(n)$
qubits. \cite[Theorem~1.3]{gretta2026fourier}
now yields $\mathsf{PARITY}\in\mathsf{QAC}^0$,
a contradiction.
\end{proof}

\section{Context for OAI's approach}\label{sec:influence}

The OAI proof shows a parity lower bound by showing a bound that looks like, 
\begin{align*}
    \Vlr{\Pi_{Q \geq k} C P_S C^\dag \Pi_{Q=0}} \leq \eps(d,k,m)  \tag{$\ast$} 
\end{align*}
for product projectors $P_S$ on depth $d$, $m$-ancilla circuits $C$. Clearly it is sufficient to upper bound this quantity because $C = \FANOUT_k$ attains the maximum $1/2$ with $|S| = 1$. Thus, any $< 1/2$ bound on this quantity suffices for a lower bound.

The OAI proof does not explain any interpretation or insights behind this quantity. Here we will explain that this quantity is just the Fourier tail of the Heisenberg-evolved measurement $P_S$ associated with the input-preserving version of $C$ (obtained by copying over the input qubits at the start). 

A motivation for studying these Fourier tails is simply that bounding them is \emph{necessary} for obtaining Parity/Fanout lower-bounds (even against exact computation), as shown by \cite{gretta2026fourier}. These also directly given a bound on influence, because for any function $f : \bin^n \to \mathbb{R}$, 
\begin{align}
    \Inf[f] &= \sum_{k = 1}^n W_{\geq k}[f].
\end{align}
In this section, we discuss the significance of this ``localization bound" and its connections to parity lower bounds, in particular, why it allows for the ``local" approximations used in their proof. We remark that the actual locality obtained OAI's proof still polynomially large in $m$, but it is sufficient for a $\Omega(\log \log \log n)$ depth lower-bound for Parity. It is the dual of a weight $k$ Fourier tail in the same way that $\PARITY$/high influence is a dual of $\FANOUT$/influence-spread. 

The connections between approximate fanout/parity, Fourier tails and state-preparation tasks were already established in \cite{gretta2026fourier}, and here we simply discuss the relevant parts to OAI's approach in more detail. For example the following lemma, connects the threshold concentration bounds on $\QACZ$ circuits to their Fourier mass.

\begin{lemma}[Lemma 4.1 of \cite{gretta2026fourier}]\label{lem:qlmntothres}
Suppose there exists a depth $d$, $m$-ancilla $\QACZ$ circuit that computes a function $f : \bin^n \to [-1,1]$. Then, there exists a depth $O(d)$, $m' = m+2n+1$-qubit $\QACZ$ circuit $C'$, that, on a designated set of qubits $Q$ with $|Q| = n$ satisfies, for all $1 \leq k \leq n$, 
$$\Vlr{\Pi_{Q \geq k} C' \kb{0^{m'}} C'^\dag \Pi_{Q=0}} \geq \frac{\sqrt{W^{\geq k}[f]}}{{2}}$$
\end{lemma}
The constant-factor depth blow-up in the original lemma is a result of a more general connection.  
For our purposes of connecting the matrix element quantity to Fourier mass, we will modify their proof to retain the same depth below. 

%By \cite{gretta2026polylogarithmicweightdickestatesqac0} this also provides bounds on approximating parity and several other tasks. 

\subsection{Explanation of the bounded quantity}

First we will start with the boolean function $f_{C,\eta}$ associated with a circuit $C$ and an \emph{arbitrary} ancilla state $\ket{\eta}_A$ as follows. Rather than writing output to a designed target, it will be convenient to directly measure a product projector $P_S$, e.g, $\kb{\vec{0}_S}$. This remains equivalent to the usual single-output $\QACZ$ setting, since one can use a fresh ancilla $a$ to write the outcome using the gate $(I - 2\kb{\vec{0}_S} \otimes \kb{-}_q)$. 

Letting $X$ denote the input register, define, 
\begin{align}\label{eq:observ}
O_{C, \nu, P_S} &:= \bra{\eta}_A \otimes H^{\tens n}_X \cdot C (I - 2P_S) C^\dag \ket{\eta}_A \otimes H^{\tens n}_X \\
&= I - 2 \bra{\eta}_A \otimes H^{\tens n}_X \cdot C \P_S C^\dag \ket{\eta}_A \otimes H^{\tens n}_X .
\end{align}
Then, the associated $f_{C,\nu, P_S} : \bin^{|X|} \to [-1,1]$ is given by,
$$f_{C,\nu, P_S}(x) := \braket{x | O_{C,\nu, P_S} | x}.$$
Note this is the Hadamard-conjugated version of the same observables definition in \cite{gretta2026fourier}. Now, for any string $z \in \bin^{|X|}$, let $\Pi^z_{X\geq k}$ be the projector onto the subspace of strings of Hamming distance $\geq k$ from $z$ on qubits $X$. Then:

\begin{lemma}\label{lemma:directqlmn}
Let $C$ be any  $\QACZ$ circuit with ancilla state $\ket{\eta}_S$ and associated output measurement $P_S$. Let $X$ be the set of input qubits, then

\begin{align*}
   \max_{z} \Vlr{\Pi^z_{X \geq k}  C P_S C^\dag \Pi^z_{X = 0}} \geq \frac{1}{2} \sqrt{W_{\geq k}[f_{C^\dag,\eta,P_S}]}.
\end{align*}

\end{lemma}
\begin{proof}
Let $|X| = n$ and $\ket{\wh{x}} := H^{\tens n} \ket{x}$ 
The Fourier coefficients of $f := f_{C^\dag, \eta,S}$ are identified by $y \in \bin^{|X|}$, defined as, 
\begin{align}
    \wh{f}(y) &:= \Ex_{x} \blr{(-1)^{x\dot y} f_{C^\dag,\eta,A}} \\
    &= \Ex_{x} \blr{(-1)^{x\cdot y} \braket{x | O_{C^\dag,\eta,S}|x}} \\
    &= - 2 \Ex_{x} (-1)^{x\cdot y} \braket{\eta, \wh{x} | C P_S C^\dag | \eta, \wh{x}} \\
    &= - 2^{-n} \sum_{z,z'} \Ex_{x} (-1)^{x \cdot (y \oplus z \oplus z')} \braket{\eta, z | C P_S C^\dag | \eta, z'} \\
    &= - 2 \Ex_{z} \braket{\eta, z \oplus y| C P_S C^\dag| \eta, z}.
\end{align}
Then,
\begin{align}
    \frac{1}{4} W_{\geq k}[f] &= \sum_{|y| \geq k} \lr{\Ex_{z} \braket{\eta, z \oplus y| C P_S C^\dag| \eta, z}}^2 \\
    &\leq \Ex_{z} \sum_{|y| \geq k} \vlr{\braket{\eta, z \oplus y| C P_S C^\dag| \eta, z}}^2 \\
    &= \Ex_{z} \Vlr{\kb{\eta}_A \otimes \Pi^z_{X \geq k}  C P_S C^\dag \ket{ \eta, z}}^2  \\
    &\leq \Ex_{z} \Vlr{\Pi^z_{X \geq k}  C P_S C^\dag \Pi_{X=0}^z}^2. \label{eq:here566}
\end{align}
Since the expectation of this operator norm quantity in \cref{eq:here566} is at most its maximum, the lemma follows. 
\end{proof}

Then from OAI's \cref{thm:mainthm} we get the following Fourier tail bounds via \cref{lemma:directqlmn}.

\begin{corollary}
Let $C$ be a depth $d$ $\QAC$ circuit with $m$ total qubits, that computes a function $f : \bin^n : \to [-1,1]$. Then, for any $1 \leq k \leq n$, 
    $$\frac{\sqrt{W^{\geq k}[f_C]}}{{2}} \leq \exp_2(-k^{1-\lambda_d(m,k)}),$$
    where $$\lambda_d(m,k) = \Theta\lr{\lr{\frac{C \log m}{\log k}}^{2-2^{1-d}}\lr{\frac{1 + \log \log m}{\log k}}^{2^{-d}}}.$$
\end{corollary}

Next, we show the bi-directional equivalence of this tail bound to the Pauli spectrum tails of the corresponding dirty computation circuit. Before doing so, we note that the equivalence of the scalar version already follows from the reduction in \cite{gretta2026fourier} and we re-state the relevant part below. 

\begin{lemma}[From proof of Lemma 4.3 in \cite{gretta2026fourier}]
Let $C$ be any depth $d$ $\QACZ$ circuit and $P_S$ be a product projector. For every $16 \leq k\leq |X|$, with $\ell =  \lfloor k / \log^2 k \rfloor$, there exists a $\QACZ$ layer $L$ acting on a fresh $\ell$-qubit input register $T$ and qubits $X$, such that, the circuit $C' = LC$ satisfies, 

$$\max_{\ket{\eta} \in \mathcal{H}_{X,A}} \sqrt{W_{\geq \ell}[f_{\eta,C',P_S}]} \geq  \Vlr{\Pi_{X \geq k}^+ C P_S C^\dag \Pi^+_{X =0}}.$$
\end{lemma}

\subsection{Localization is equivalent to operator Fourier/Pauli tails}\label{sec:pauli}
Here we show that a localization bound on $C$ is simply a Fourier tail bound of $CL$, where $L$ is a layer that copies all the inputs. This modification turns $C$ into a dirty computation circuit  (somewhat a misnomer since it requires the inputs to cleaned). 

For a (Hermitian) observable $O_{X,A}$ on a designated input register $X$ and ancilla register $A$, define its \emph{operator}-valued coefficient corresponding to a subset $T \subseteq X$,
\begin{align}
    \wh{O}_X(T) := \Ex_{x \sim \bin^n} (-1)^{|x_T|} \bra{x}_X \tens I_{A} \cdot O \cdot \ket{x}_X \tens I_A. 
\end{align}
From hereon, we will write such contractions compactly by dropping the $I$, e.g. $\braket{x|O|x}_X$. 
Then, the $W_{\geq k}[O]$ is an operator given by, 
\begin{align}
    W_{X\geq k}[O] := \sum_{T \subseteq X: |T| \geq k} \wh{O_X}(T)^2.
\end{align}

Below we will use $\ket{\wh{z}} := H^{\tens n} \ket{z}$ for $z \in \bin^n$ and let $\Pi^{\wh{z}}_{\geq k},\Pi^{\wh{z}}_{=0}$ be the $\ket{\wh{z}}$ basis analogues of $\Pi_{\geq k}, \Pi_{=0}$. Then, for any Hermetian $O_{X,A}$, the same argument as \cref{lemma:directqlmn} gives,  
\begin{align}
        W_{X \geq k} [O]  &\preceq \max_{z \in \bin^{|X|}} \Vlr{\Pi^{\wh{z}}_{X \geq k} O \Pi^{\wh{z}}_{X=0}}^2 I_A. \label{eq:gen42}
\end{align}

\begin{lemma}
Let $C$ be any unitary acting on a partitioning of the qubits $T = \clr{t_1, \dots t_n},A$ and let $P_S$ be any product projector. Let $X = \clr{x_1, x_2 \dots x_n}$ be a fresh set of input registers and define $L := \bigotimes_{i \in [n]} \cnot(x_i, t_i)$. Then, for $C' = LC$ and $O := C' P_S C'^\dag$, 
$$\max_{z} \Vlr{\Pi^{\wh{z}}_{T\geq k} C P_S C^\dag \Pi^{\wh{z}}_{T=0}}^2 = \Vlr{W_{X \geq k}[O]}.$$ 
\end{lemma}
\begin{proof}
Identify subsets of $X$ through bitstrings $y \in \bin^n$, 
    \begin{align}
    \wh{O}(y)  &:= \Ex_{x} (-1)^{x\cdot y} \bra{x}_X | C' P_S C'^\dag \ket{x}_X \\
    &= \sum_{w,z} \Ex_{x} (-1)^{w\oplus z\oplus y} \Pi^{\wh{w}}_{T = 0} C P_S C^\dag \Pi^{\wh{z}}_{T = 0} \\
    &= \sum_{z,w=z\oplus y} \Pi^{\wh{w}}_{T = 0} C P_S C^\dag \Pi^{\wh{z}}_{T = 0}. \label{eq:here32}
\end{align}
Then, since unequal blocks are orthogonal,  
\begin{align}
   W_{X\geq k}[O] &= \sum_{|y| \geq k}  \lr{ \sum_{z} \Pi^{\wh{z}}_{T = 0} C P_S C^\dag \Pi^{\wh{z \oplus y}}_{T = 0}  } \lr{ \sum_{z} \Pi^{\wh{z\oplus y}}_{T = 0} C P_S C^\dag \Pi^{\wh{z}}_{T = 0}  } \\ 
   &= \sum_{z} \Pi^{\wh{z}}_{T = 0} C P_S C^\dag \Pi^{\wh{z}}_{T \geq k} C P_S C^\dag \Pi^{\wh{z}}_{T = 0}.
\end{align}
This is block-diagonal and therefore its operator norm is the maximum of that of each block.
\end{proof}

We remark that this Fourier formulation is equivalent to the Pauli spectrum formulation of $\QACZ$ that was introduced in \cite{nadimpalli2024pauli} (after extending to its operator-valued analogues). In fact, the same argument as above also holds if we were to use Pauli weight $\geq k$ tails because $O$ diagonal in the computational basis on $x_1,\dots x_n$, and only contains Pauli $Z$ components on them (and note \cref{eq:gen42} also applies to Pauli convention with $k \to \lfloor k/2 \rfloor$). 
Therefore, ``localization" is simply the tail bound on the operator Fourier spectrum, or equivalently the Pauli spectrum of the Heisenberg-evolved measurements on $\QACZ$ circuits. 

\subsection{Polynomial Approximations}\label{sec:polyapprox}

%As explained above, this quantity bounds the influence bound of the qubits in $Q$ on the boolean-outcome measurement $P_S$, we will refer to it as the ``influence bound" on $C$.  
% is not the first time the
The quantity in $(\ast)$ has been previously been studied by humans and has been a known target for showing $\PARITY \not \in \QACZ$. For e.g. \cite{anshu2023} uses it to given concentration bounds on $C P_S C^\dagger$, and \cite{anshu2025computational} cites this to address a special case of $\QACZ$. The quantity is also central to the arguments in \cite{gretta2026fourier} connecting any non-negligible Fourier tails to exact Parity. Additionally, \cite{kuwahara2017localreversibilityentanglementstructure} uses this quantity to bound the locality of the sandwiched operator.

The main tool for bounding these tails/influence comes from \cite{anshu2023} and is an approximation of this matrix element of $C P_S C^\dag$ by a degree $< k$ polynomial. Although prior works also attempt similar low-degree approximations, they encounter a barrier at $n^{1+\Theta(1)}$ ancillae due to lower bounds on the approximate degree of $C P_S C^\dag$ \cite{anshu2025computational}. 

This low-degree approximation is a spectrally-lifted form of the classical $\ACZ$ approaches such as the  Razborov-Smolensky low-degree approximation over finite fields \cite{razborov1987lower,smolensky1987algebraic} which provide a \emph{worst-case} error guarantee over the inputs. However, note that for $\QACZ$ the approximation must be over reals since $\QACZ[2] = \QACZ[p] = \QACZ_f$ for any $p$. In the quantum setting the analogous error is measured in operator norm, and therefore, controlling it becomes a challenge when the number of ancillae is  $n^{1+\Theta(1)}$.  

First we state the known classical tools and their analogous quantum notions below.

%It turns out that a similar approach does work, provided one is willing to add another $\log$ to help balance these parameters. 

\begin{lemma}[Polynomial approximation of NOR \cite{NisanSzegedy1994,sherstovalpoly}] \label{lem:chebyshevnor}
There's an absolute constant $c_0$ such that for all $n$ and $m \leq n$, and $\eps \in (0,1)$, there exists a real polynomial $q$ to approximate $n$-bit $\NOR$ on the Hamming weights $\leq m$ as follows. 
For $x \in \bin^n$, 
\begin{align}
    q(x_1, x_2 \dots x_n) = \sum_{S \subseteq [n] : |S| \leq k} c_{S} \prod_{i \in S} x_i
\end{align}
such that, 
\begin{enumerate}
   \item $q(0^n) = 1$, and for all other $|x| \leq m$, $\vlr{q(x)} \leq \eps$.  
   \item $\sum\limits_{\substack{S \subseteq [n] \\ |S| \leq k} }\vlr{c_S} \leq \lr{\frac{8 n}{m}}^k$ 
    \item $k := \deg q \leq c_0 \min\lr{m, \sqrt{m \log_2(2/\eps)}}$ 
\end{enumerate}
\end{lemma}
\begin{proof}
There are several classical results that achieve this using Chebyshev polynomials. For e.g. Theorem 4.5 of \cite{sherstovalpoly} gives a univariate polynomial of degree $k$, $q'(z) = \sum_{j=0}^k a_j z^j$ such that $q'(0) = 1$ and $|q'(y/m)| \leq \eps$ for $y\in [m]$, and $|q'(z)| \leq 1$ for $z \in [0,1]$. Lemma 2.8 in the full version bounds the coefficient sum $\sum_{j} |a_j| \leq 8^k$. Then, the claimed polynomial is obtained by $q(x) = q'((x_1 + x_2 \dots x_n)/m)$. This satisfies (1.) and (3.) and, 
\begin{align}
  \sum_{S \subseteq [n] : |S| \leq k} |c_S| \leq \sum_{j = 0}^k |a_j| \lr{\frac{n}{m}}^j \leq \lr{\frac{8n}{m}}^k
\end{align}
Sherstov doesn't provide an explicit value of $c_0$, but a sufficient value is $c_0 = 6$. 
\end{proof}

One can obtain a direct analogue for approximating the operator $\kb{0^n}$ by replacing each $x_i$ term with the projector $\kb{1}_i$ on the $i$th qubit. Using the joint continuous functional calculus, we can lift a polynomial approximation on boolean functions to any Hilbert space to approximate general products of commuting projectors.

\begin{lemma}[Spectral Lifting]\label{lem:spectrallifting}
Let $\mathbf P=(P_1,\ldots,P_n)$ be commuting orthogonal
projections with joint spectrum $\Sigma\subseteq\{0,1\}^n$.
For $S\subseteq\{0,1\}^n$, let $E_S= \Pi_{i \in S} P_i$.
Then every polynomial $p$ and function
$f:\{0,1\}^n\to\mathbb C$ satisfy
\[
  \bigl\|(p(\mathbf P)-f(\mathbf P))E_S\bigr\|_{\mathrm{op}}
  = \|p-f\|_{\ell^\infty(S\cap\Sigma)}
  \le \|p-f\|_{\ell^\infty(S)}.
\]
\end{lemma}

\begin{proof}
Apply the continuous functional calculus
to $(p-f)\mathbf 1_S$.
\end{proof}

Applying this to \cref{lem:chebyshevnor} results in:

\begin{corollary}[Product Projector Polynomial Approximation]

Let $P_i$ be orthogonal projectors on single qubits and set
\[
  P =\prod_{i=1}^n P_i,
  \qquad
  \Pi_{\le m}
  =\mathbf 1_{[0,m]}\!\left(\sum_{i=1}^n(I-P_i)\right).
\]
For every $1\le m\le n$ and $\eps\in(0,1)$, there exists
a self-adjoint operator
\[
  \tilde{P} =\sum_{\substack{S\subseteq[n]\\|S|\le k}}
       c_S\prod_{i\in S}(I-P_i),
  \qquad c_S\in\mathbb R,
\]
such that
\[
  \tilde{P}P = P,
  \qquad
  \|(\tilde{P}-P)\Pi_{\le m}\|_{\mathrm{op}}\le\eps,
\]
and
\[
  \sum_S|c_S|\le \lr{\frac{8 e |S|}{m}}^k
  \qquad
  k\le c_0\min\{m,\sqrt{m\log(2/\eps)}\}.
\]
\end{corollary}

\begin{proof}
Take $P=q(I-P_1,\ldots,I-P_n)$ and apply \cref{lem:spectrallifting} on $\{x:|x|\le m\}$, noting that
$\NOR(I-P_1,\ldots,I-P_n)=P$.
\end{proof}

\noindent For our purposes, product projector polynomial decompositions are operationally equivalent to Pauli decompositions, which were first studied for $\QACZ$ in \cite{nadimpalli2024pauli}. For instance, the following elementary fact gives a product polynomial for any rank $1$ reflection. 

\begin{fact}[Polynomial decomposition of rank 1 projectors] \label{fact:paulipoly}
Let $\ket{\psi}$ be any $n$-qubit state, then $\kb{\psi}$ can be decomposed as a polynomial over product projectors $Q$ with total coefficient sum $W(Q) \leq 3^{n}$.  
\end{fact}
\begin{proof}
Denote the Pauli decomposition of $\kb{\psi}$ by $\kb{\psi} = \frac{1}{2^n} \sum_{P} \alpha_P P$. We diagonalize each non-dentity pauli into its eigenbasis, i.e, each $\sigma_j := \kb{j;+} - \kb{j;-}$ for $j \in [3]$. 

Each Pauli string with $k$ non-identity terms gets expanded into $2^k$ product projector strings. We have

\[W(Q) \leq \frac{1}{2^n} \sum_{k} \sum_{\text{weight } k P} |\alpha_P| 2^{k}.\]

Cauchy-Schwarz completes the bound, 

\begin{align}
   W(Q) &\leq \frac{1}{2^n} \sum_{k} \sum_{\text{weight } k P} |\alpha_P| 2^{k} \\
   &\leq \frac{1}{2^n} \left(\sum_{P} |\alpha_P|^2\right)^{1/2} \left(\sum_{k} \sum_{\text{weight } k P} 4^{k}\right)^{1/2} \\
   &= \frac{1}{2^n} \left(2^n\right)^{1/2} \left(\sum_{k} \binom{n}{k} 3^k 4^{k}\right)^{1/2} \\
   &= \frac{1}{2^n} \left(2^n\right)^{1/2} \left(13^n\right)^{1/2} \leq 3^n.
\end{align}

\end{proof}

The approach of \cite{nadimpalli2024pauli} does not use the product reflection structure of $\QACZ$, and only relies on the fact that they are rank $1$ reflections. Therefore, as soon as $n$ ancillae are allowed, this allows for reflections about cat states, which can be used to compute Parity \cite{moore1999qac0} \footnote{We credit John Wright for these important observations regarding \cite{nadimpalli2024pauli}}.

The idea of approximating $\QACZ$ circuits using low-degree polynomials over $\mathbb{R}$ first appeared in \cite{anshu2025computational} and they credit \cite{anshu2023} for this NOR approximation. The product projector $\kb{0^n}$, is a $\deg n$ polynomial that is analogous to the classical NOR function. Therefore, we can approximate with a lower degree than a generic rank $1$ reflection. This is where the crucial product structure of the reflections is used in both \cite{anshu2025computational} and in OAI's proof. 

However, as previously mentioned, the approximation error here is required to be in operator norm. Polynomially approximating the product reflection $I - 2\ketbra{0}{0}^{\otimes n}$ in operator norm runs into a lower bound of $\Omega\left(\sqrt{n \log 1/\eps}\right)$, directly lifted from the classical lower bound on approximating the NOR/AND gate. One cannot bypass this without using additional structure and in this sense, the barrier encountered by \cite{anshu2025computational} in going beyond ``slightly" super-linear ancillae, is sharp. In the OAI proof, therefore, it is crucial that the low-degree approximation is on the matrix element $\Pi_{\geq k} C^\dag P_S C \Pi_{ = 0}$ rather than just $C^\dag P_S C$.  

\subsubsection{Attempt at capturing low read}\label{sec:readattempt} We give some additional justification on studying the Fourier tails through these hamming weight block-matrix elements, informed by one of our prior attempts at solving this problem. Without small light-cones, low degree guarantees on the single-qubit Heisenberg evolved measurements (e.g. $C \kb{1} C^\dag$) are not sufficient to bypass the NOR approximation lower-bound. This is because there are hidden encoding of Fanout that also achieve this. Instead, an additional condition we hoped to formalize and propagate about $\QACZ$ was a notion of an ``approximate-read". A correct notion of read would allow the application of an approximate version of Finner's inequality, allowing us to argue Hamming weight concentration. 

A potential workaround we tried was directly arguing this Hamming concentration 
on the \emph{states} constructed by low-depth $\QAC$ circuits. Instead of approximating $R_{\ketbra{0}{0}^{\otimes n}}$ on the whole space, it could suffice to use a state-dependent approximation. Classically, degree $O\left(\sqrt{k \log 1/\eps}\right)$ suffices to approximate a NAND gate on the first $k$ Hamming levels. States  constructed in $\QACZ$ cannot be have noticeable mass on both the Hamming level $0$ and $k$ for $k > \log^{\Omega(d)} n$, since that would violate Fourier tails \cite{gretta2026fourier}.
%Due to the low-read structure of $\QAC$, 

Informally, we hypothesized the following propagation of the bounds,
\begin{align*} 
\text{$\ell$-Hamming concentration} \implies \ell \cdot \polylog(n)\text{-read and degree approx. for the next layer} 
\\ \implies  \ell^2 \cdot \polylog(n)\text{-Hamming concentration next layer}.\end{align*}

However, even in this ideal case this would result in an $\Omega\left( \log \log n\right)$ lower bound, and any low-degree approximation on only a part of the space would result in balancing the large tails with threshold-concentration. Therefore, this requires an additional clean-up step that removes bad gates at the \emph{start} to  control the error accumulation. 

%The delicacy of these parameters makes it difficult to 
%combined with the fact that even in the ideal setting the lower bound would not be the conjectured tight one, led us to abandon this approach.

Unfortunately, most natural ways we attempted to carry this out turned out to be too too black-box to capture the correct notion of ``read'' and are killed by the counter examples in \cref{sec:blackbox}. OAI's proof only barely bypasses these counter-examples, just enough to propagate a weaker tail bound using $\poly(n)$ degree approximations, via an induction on the Fourier/threshold level itself. This is still quite far from the $\polylog(n)$ ones we believe in. Therefore, the correct notion of ``low read" remains to be identified but it has the potential to establish much sharper bounds.

\subsection{On the sharpness of OAI bounds}

We restate their main theorem below for convenience. 
\getkeytheorem{oai-qac-thm}

\noindent Most directly, this quantity is the Fourier tail of the corresponding input-preserving (dirty-computation) $\QACZ$ circuit whose output measurement is $P_S$. 
Since any single-output circuit can be turned into such a circuit by copying over the inputs at the start, the loss $\lam(k,s,d)$ directly controls the Fourier tail of any (possibly real-valued)  $f \in \QACZ(d,s)$, giving, 
$$W_{\geq k}[f] \leq \exp_2(-t^{1-\lambda(k,s,d)}).$$

This bound also controls the total influence of any measurement $P_S$. In the dual picture, this bound controls the ability of $\QACZ$ reflection gate, which has the form $(I - 2P_S)$, to transfer between the ground space of the hamiltonian $H = \sum_{i \in T} U^\dag \kb{1}_i U$ and an energy $\geq t$ eigenspace. Furthermore, it can be interpreted as ``approximate-fanout" or the ``influence-spread" of the encoded product measurement $U P_S U^\dag$ on the physical registers $T$ (and hence our attempts to connect it read). 

When $S$ is a single qubit, the influence of the qubits from $T$ on $P_S$ is directly   connected to $\FANOUT$ controlled on its Hadamard conjugate, $HP_SH$, to $T$. This bound controls strength of \emph{approximate} fanout where $t$ is fanout-width. This explains the independence on $|T|$: For any $t = \polylog(n)$, one can attain the maximum of this quantity, $1/2$ in $\QACZ$, regardless of $|T|$. For example, this is achieved by the ``poor-man's fanout" gadget of \cite{gretta2026fourier}, or the $W$-amplification gadget of \cite{grier2026tc0} and also by preparations of arbitrary symmetric states of $\leq \polylog(n)$ Hamming weight \cite{gretta2026polylogarithmicweightdickestatesqac0}. 

All these interpretations are functionally equivalent due to the many reductions between Fanout and other tasks in $\QACZ$.

Note due to our ancilla-independence result, the distinction between size and ancillae does not materially affect any bounds. Although the $\lambda_d(k,s,d)$ established by OAI's bound becomes trivial at $d = \Theta(\log \log \log n)$, or super-polynomial regimes of $s$, when limited to $s = \poly(k)$ , the decay parameter is $k^{1-o(1)}$, which is sharper than the one initially established in the LMN theorem for $\ACZ$ (only in this regime) \cite{lmn1993ac0}. However, the original LMN theorem was not tight and the $\ACZ$ tight tail bounds, established by \cite{tal2017fourierac0}, have a $t^{1-\lambda(k,s,d)} = t/(\log s)^{O(d)}$ scale decay. We certainly do not believe OAI's bounds are anywhere close to tight for $\QACZ$, and the below comparison highlights this gap between $\QACZ$ and $\ACZ$.  
\begin{align}
\lam_{\AC}(k,s,d) &= \frac{O(d) \log \log s}{\log k}  \tag{\cite{tal2017fourierac0}} \\
\lam_{\QAC}(k,s,d) &= \Theta\lr{\lr{\frac{O(\log s)}{\log k}}^{2-2^{1-d}}\lr{\frac{1 + \log \log s}{\log k}}^{2^{-d}}} \tag{OAI}.
\end{align}

First, we state the parity lower bound that follows from this influence bound. 
\begin{corollary}
$\PARITY_t/\FANOUT_t \not \in \QAC(d, o(t^{C_d (\log t/ \log \log t)^{\frac{1}{2^{d+1} - 2}}}))$ 
\end{corollary}
\begin{proof}
    Since perfect fanout on $t$ targets saturates the $1/2$ bound, for a fixed $d$, achieving $\lam_d(n,t) \geq 1$ requires $n$ ancillae where, 
\begin{align}
    n \geq t^{C_d (\log t/ \log \log t)^{\frac{1}{2^{d+1} - 2}}}.
\end{align}
where $C_d$ a constant dependent on $d$. 
For $d = \Theta(\log \log \log t)$ this bound becomes polynomial in $t$, which gives us an $\Omega(\log \log \log t)$ depth lower bound for $\FANOUT_t$ with $\poly(t)$ ancillae.  
\end{proof}

\begin{corollary}
$\PARITY_n/\FANOUT_n \not \in \QAC(o(\log \log \log n), \poly(n))/\qpoly$
\end{corollary}
\section{On black-box-composable properties of QAC0}\label{sec:blackbox}
$\ACZ$ circuits are known to be approximable by polylogarithmic-degree probabilistic polynomials (over both finite fields and $\mathbb{R}$) \cite{Harsha_2018,razborov1987lower,smolensky1987algebraic,srinivasan2021probabilisticdegreenvariateboolean}. Furthermore, this property supports black-box composition, i.e., any such polynomial, when composed with an $\ACZ$ circuit, results in an approximate-low degree polynomial.  
%however, allowing ancillae requires stronger than average case guarantees
%s\footnote{This is regarding a measurable output qubit, the story is completely different when this refers to phase oracles.}

One can hope to find a similar property of $\QACZ$ circuits, and prior works have indeed attempt to do so via approximately low-degree operator polynomials. Note, unlike $\AC[2] \neq \AC[3]$, it is the case that $\QAC[2] \in \QACZ[p]$ for any prime $p$, and thus one cannot expect to show a Parity lower-bound for $\QACZ$ using an approach that also works when $\mod 3$ gates are included. Nevertheless, the analogues of \cite{razborov1987lower,smolensky1987algebraic} over reals are a natural fit. The previous-best known lower-bound for general depths \cite{anshu2025computational,dong2025linearsizeqac0channelslearning} does indeed approximate $\QACZ$ circuits with ``low"-degree polynomials over reals, by propagating this as a black-box composable property. Notably the approach breaks down at quadratic sized-circuits. In fact, there is a there is a sharp barrier to improving this approach, even slightly, due to its black-box nature. 

At a high level OAI's proof looks similar to the ones of \cite{nadimpalli2024pauli,anshu2025computational}, in that they all approximate $\QACZ$ with low-degree operator polynomials. However, it differs from these approaches in critical ways to bypass these barrier. For instance, OAI's proof, as well as all known lower-bounds that apply to the general polynomial ancilla regimes \cite{pade2020depth2qaccircuitssimulate,joshi2026improvedlowerboundsqac0,rosenthal2021qac0} do not identify a black-box composable property of these circuits. In contrast, both \cite{nadimpalli2024pauli} and \cite{anshu2025computational} do so for their respective limited-ancilla restricted classes. The earlier restricted-ancilla lower bound of
\cite{fang2006qlb} also propagates a black-box composable
property, which is the existence of a certain type of restriction.

Another closely related notion to approaches that propagate a black-box composable property is ``natural proofs". The class $\QACZF$, for instance proof barriers against such proofs, both because it contains $\TC^0$ \cite{hoyer2005fanout} (which has well established barriers \cite{reingoldbarrier,RAZBOROV199724}), 
and because it can strong prepare pseudo-random unitaries \cite{foxman2025pru,li2026naturalproofsquantumstate}. The possibility of general proof barrier (e.g. against natural proofs) for $\QACZ$ has been discussed in prior work \cite{li2026naturalproofsquantumstate}. The Fourier tail bound (in the operator formulation) propagated by OAI not a natural property, and our pseudorandomness results also do not necessarily rule out this possibility.  

For an appropriately chosen property $\mathcal{P}$ of $\QAC$ unitaries, an approach that argues $UL$ satisfies $\mathcal{P}$ only using that $U$ (and $U^\dag$) both satisfy it, can construe a natural-proof. Interestingly there are no such approaches for $\QACZ$ lower bounds that work in the case truly super-linear ancillae ($n^{1+\Theta(1)}$), nor are there any proof barriers (e.g. analogous to \cite{RAZBOROV199724}) known for $\QACZ$. 

%These type of circuit-lower bound barriers are usually established via construction of pseudorandom  objects in that circuit class. We show that these constructions are not possible in $\QACZ$. 

\subsection{Limitations of existing approaches} 
The previously known general depth lower bound approach \cite{anshu2025computational,nadimpalli2024pauli} all attempt a black-box induction argument. This is a valid strategy for showing classical lower-bounds, for instance the properly of being a low-degree probabilistic polynomial is preserved under composition with $\ACZ$ circuits \cite{razborov1987lower} (even over reals \cite{ac0probpoly}). Notably, Fourier concentration is not such a property and the proof of the LMN theorem \cite{lmn1993ac0} is not a black-box propagation.   

However, the tail bounds for $\QACZ$ are uniquely connected to the hardness of several other tasks. One may hope that a strong enough tail bound might also be sufficient to certify a circuit that is not capable of any hidden fanout-like correlations, e.g., a $\QACZ$ circuit. \cite{gretta2026fourier} only establish the necessity of such a bound but it is by itself not strong enough to fully characterize $\QACZ$, especially under the belief that it cannot implement Indexing. In fact, it is not even strong enough to detect certain encodings of hidden $\FANOUT$. Characterization of the ``read-k" properties of $\QACZ$, or more generally whether there is any influence-like property that suffices as a potential function for $\QACZ$ lower bounds, remains unresolved.

The main propagation step in OAI's proof shows if $\clr{L_1U, UL_2}$ (and their inverses) satisfies the tail bound, then $L_1 U L_2$  (and its inverse) also does. Note the proof itself treats $U$ as a black-box beyond this and hence this two-sided layer-removal is crucial as we explain next.

To concisely describe the tail bound on both $U$ and $U^\dag$, wrt all product basis, we will refer to $\calF(U)$ defined as the smallest family of unitaries containing $U$ that is closed under products by single qubit unitaries and inverses. 
Bounding this quantity using low-degree approximations is an approach that several humans have been trying for a while. The common theme in all the failed proofs we know of is that they were too ``black-box". 

Interestingly, OAI's proof is only slightly non-blackbox, just enough to circumvent the limitations but still not enough to detect encoded Fanouts. To explain this, we  first isolate the statement of their main step that propagates the tail bound. 
\getkeytheorem{oai-main}
In \cref{sec:oaiproof}, we provide a human-rewritten proof of this lemma as well as the general depth tail bound, which follows immediately by a depth induction. 
As mentioned previously, proving a decay on these block-matrix elements using Chebyshev polynomial approximations is an approached that was attempted in prior work, as well as the ongoing work to our knowledge. We will explain next why these human attempts (that we knew of) could not have succeeded due to the existence of certain counter-examples. 

\subsubsection{Missing structure in failed human attempts}
It is tempting to assume the tail bound as an inductive hypothesis on $\calF(U)$ and then attempt to propagate it for one more layer, e.g., to $UL$. It turns out many natural attempts at propagation such as this too black-box to succeed.
In particular, any inductive step going from depth $d-1$ circuits to a depth $d$ circuit $C$ must crucially use the inductive hypothesis on \emph{both} the depth $d-1$ circuits obtained by removing a layer from either end of $C$. 
In other words, any proof of the tail bound for $L_1 U L_2$, such as \cref{lem:main}, must rely on the fact that \emph{both} $L_1 U$ and $U L_2$ satisfy $(\ast)$. Note it does not suffice to merely relying on $U$ and its inverse, even across all product basis, since $\cal{F}(U)$ is already contains all these. 

To motivate where these barriers come from, consider the following state, 
\begin{align}
\ket{\Cat_{\epr}} := \frac{1}{\sqrt{2}} \lr{\frac{\ket{00} + \ket{11}}{\sqrt{2}}}^{\otimes n/2} + \frac{1}{\sqrt{2}} \lr{\frac{\ket{01}+\ket{10}}{\sqrt{2}}}^{\otimes n/2}
\end{align}
Observe that any product state on $m$ qubits has $\leq 2^{-O(m)}$ overlap with $\ket{\Cat_{\epr}}$ and thus a reflection about it $U := (I - 2\kb{\Cat_{\epr}})$ satisfies $(\ast)$ with exponential decay. However, one can go from this unitary to $\FANOUT_n$ under $\QACZ$ reductions. Building on this idea of ``hidden fanout", we can concretely show that attempts to propagate the induction in a fully black-box manner, i.e, from $U$ and $U^\dag$ to even just one of $UL$ or $LU$, are bound to fail.

\iffalse
However, for $L = \bigotimes_{i \in [n/2]} (H \cnot)$,
\begin{align}
    L U L^\dag = \lr{ \ket{0^{n/2}}  + \ket{1^{n/2}}} \lr{ \bra{0^{n/2}}  + \bra{1^{n/2}}} \otimes \kb{+^{n/2}}
\end{align}
is essentially $\FANOUT_{n/2}$ with $\kb{+^{n/2}}$ as control. 
\fi

\begin{example}[Outer layer black-box propagation failure]
There is a $n$-qubit unitary $U$ such that every $V \in \calF$ satisfies $(\ast)$ with sub-gaussian tails, i.e. a $c \cdot 2^{-O(t)}$ decay, but there is a $\QNC^0$ layer $L$ and subsets $S, T$ and $t = n^{\Theta(1)}$ such that,
    $$\Vlr{\Pi_{T \geq t} L U \Pi_{S=0}  U^\dagger L \Pi_{T=0}} = \Theta(1)$$
\end{example}
We will use the same example as above, i.e, $U := (I - 2\kb{\Cat_{\epr}})$ for even $n \geq 4$, to formally argue $(\ast)$ is satisfied. Note that $U = U^\dagger$. To prove $(\ast)$ for all $V \in \cal{U}$, it suffices to consider the projectors  $\Pi^{\nu}_{T \geq t}$ and $\Pi^{\nu}_{T=0} = \bigotimes_{i} \kb{\nu_i}$ defined wrt to arbitrary product basis $\ket{\nu}$. For any product projector $P_S$, expanding out the reflection gives,   
\begin{align}
   \Vlr{\Pi_{T\geq t}^{\nu} U P_S U \Pi^{\nu}_{T=0}} &\leq  \Vlr{\Pi^{\nu}_{T\geq t} P_S \Pi^{\nu}_{T=0}} + 2 \Vlr{\Pi^{\nu}_{T= 0} P_S \ket{\Cat_{\epr}}} + 2 \Vlr{\Pi_{T=0} \ket{\Cat_{\epr}}} \\
   &\leq 2^{-O(t)} + 2^{-O(|T|)} \leq 2^{-O(t)}
\end{align}
However, since $U$ swaps the cat branches, letting  $L = \bigotimes_{i \in [n/2]} \cnot$ gives,
\begin{align}
 UL \ket{+0}^{\tens n/2} &= U \lr{\frac{\ket{00} + \ket{11}}{2}}^{\tens n/2} \\
 &= - \lr{\frac{\ket{01} + \ket{10}}{2}}^{\tens n/2}.
\end{align}
And $\cnot(a,b) \kb{1}_b \cnot(a,b) = \kb{01} + \kb{10}$. Thus, taking and $S = {1}$ to be the first qubit, and  $T = \clr{2i}_{i=2}^{n/2}$ to be the $2$nd qubit of every pair, violates any decay at every $1 < t \leq n/2-1$ as below,
\begin{align}
 \Vlr{\Pi_{T\geq t} LU \Pi_{S=0} UL \Pi^{\nu}_{T=0}} &=  \Vlr{ (L\Pi_{T\geq t}L) U \Pi_{=0} U (L \Pi_{T=0} L) } \\
 &\geq \Vlr{(L \Pi_{T \geq t} L^\dag U) \kb{0}_1 (U L \ket{+0}^{\tens n/2})} \\
 &\geq  \Vlr{(L \Pi_{T \geq t} L^\dag) \otimes \lr{\frac{\bra{01}- \bra{10}}{\sqrt{2}}}_{12} U \kb{0}_1 \lr{\frac{\ket{01} + \ket{10}}{\sqrt{2}}}^{\tens n/2}} \\
 &= \frac{1}{2} \Vlr{(L \Pi_{T \geq t} L^\dag) \lr{\frac{\ket{01} + \ket{10}}{\sqrt{2}}}^{\tens n/2-1}} \\
 &= 1/2.
\end{align}

Recall while interpreting as influence/Fourier tails (\cref{lemma:directqlmn}), the corresponding circuit that runs on the input is $C^\dag$). Propagating the bound via a layer added next to the ``inputs", similar to the classical Switching Lemma, bypass the above counter example, but fails more sophisticated ones. 

\begin{example}[Single layer black-box propagation failure]
There is a $n$-qubit unitary $U$ such that every $V \in \calF$ satisfies $(\ast)$ with sub-gaussian tails, i.e. a $c \cdot 2^{-t/\polylog(n)}$ decay, but there is a $\QACZ$ layer $L$ and subsets $S, T$ and $t = n^{\Theta(1)}$ such that,
    $$\| \Pi_{T \geq t} U L \Pi_{S=0} L U \Pi_{T=0} \| = \Theta(1)$$
for some subset $S, T$ and $t = n^{\Theta(1)}$. 
\end{example}

Bypassing this single-layer propagation is not as straightforward as considering two layers as at a time. For instance, the natural approach of undoing two consecutive layers to include the depth $d-2$ hypothesis also fails. Furthermore, note that the successful propagation of \cref{lem:main} only relies on the depth $d-1$ hypotheses. 

\begin{example}
There is a unitary $U$ and layer $L$ such that every $V \in \calF(U, LU) $ satisfies $(\ast)$ with sub-gaussian tails but there's a $\QACZ$ layer $L'$ such both $L' L_1 U$ and $L_1 U  L'$ fail with at $t = n^{\Theta(1)}$ with tails at least $n^{-\Theta(1)}$.  
\end{example}

We will demonstrate a stronger example that already suffices to cover Examples 2 and 3 in the next \cref{sec:missingoai}. We remark that there are many additional constructions witnessing these counterexamples and can be easily found by asking an LLM. 

\subsubsection{Present and missing structures in OAI's approach}\label{sec:missingoai}
OpenAI's proof instead shows the tail bound for $L_1 V L_2$ while assuming it for \emph{both} $L_1 V$ and $V L_2$. It is not enough to simply assume both hypotheses and their proof actually uses them non-trivially by switching between the two dual pictures of threshold concentration and Fourier tails which requires inverting the circuit (see \cref{sec:influence}). This allows both $L_1$ and $L_2$ to be exposed as the top layer that is peeled off during the course of the proof of \cref{lem:main}. We emphasize again that simply using the inverse circuit is not enough, the layers have to be peeled from both ends to bypass these counter-examples. 

Observe that $V$ here is allowed to be arbitrary, and can be a hidden encoding of Fanout. This is precisely why one cannot use this tail bound/tail bound as ``potential function". Although Fourier tails are necessary for Parity lower bounds, and showing stronger lower-bounds requires sharper tails \cite{gretta2026fourier}, they do not suffice to characterize $\QACZ$. The below example shows that sub-gaussian tails do not remain invariant even under composition by just one additional $\QNC$ layer and thus their propagation scope is limited exactly to what OAI uses: going from tails of $L_1 V, V L_2$ (and their inverses) to $L_1 V L_2$.

\begin{example}[Failure of black-box composability] 
There is a $U$ and layers $L_1, L_2$ such that every $V \in \calF(U, L_1 U, U L_2, L_1 U L_2)$ satisfies $(\ast)$ with sub-gaussian decay but for an additional layer $L_3$, both $L_3 L_1 U L_2$ and $L_1 U  L_2 L_3$ fail it for some $t = n^{\Theta(1)}$.  
\end{example}

We will use the same idea of encoding each qubit into a larger subspace. Define, 
\begin{align}
    \ket{\phi_0} &:= \frac{\ket{0011} + \ket{1100}}{\sqrt{2}} \\
    \ket{\phi_1} &:= \frac{\ket{0101} + \ket{1010}}{\sqrt{2}}.
\end{align}
The construction uses $4m$ source qubits and $k$ target qubits labelled $[k]$, so that $n = 4m+k$. Label source qubits as $a_i,b_i,c_i,d_i$ and let $L = \bigotimes_{i \in [m]} \cz(a_i,b_i) \cz(c_i,d_i)$. 
Then, for a specially designed $U$ that we will show next, the unitaries $UL, LU, LUL$ (and their inverses) will satisfy $(\ast)$ in all basis. However, for $L' = \bigotimes_{i} \cnot(a_i,b_i)$, both $L' L U L$ and $LULL'$ will violate by having at least inverse polynomial total mass at $t = \poly(n)$.

A few comments before we describe $U$, 
\begin{enumerate}
    \item  Any $U'$ achieving, $$\Vlr{\Pi_{T \geq t} U' \Pi_{S=0}  U'^\dag \Pi_{T=0} \geq n^{-\Theta(1)}}$$
    cannot be a $\QACZ$ due to the bounds of OAI. 
    \item Furthermore, any such $U'$ can be amplified into \emph{exact} Fanout under $\QACZ$ by the reduction in \cite{gretta2026fourier}. Although, as stated, the relevant theorems (e.g. Lemma 4.3) are for $\QACZ$ circuits, the authors remark that their reductions are black-box. Indeed by carrying out the same reduction, one can show $\FANOUT_n \in \QACZ[U',U'^\dag]/\qpoly$ for any such $U'$. 
    \item Nevertheless, there exists many counter-examples to satisfy all three examples 1,2,3 which achieve \emph{no decay}, i.e., a $\Theta(1)$ violation. Furthermore, they only use $\QNC$ gates. We leave the derivation of these as a exercise for the reader's LLM. The takeaway that, all the black-box strategies discussed loose structure even for just propagating the bound under $\QNC$ layers.
\end{enumerate}
Now we will describe the unitary witness the above. Let $\Pi_i = \kb{\phi_0}_{a_ib_ic_id_i} + \kb{\phi_1}_{a_ib_ic_id_i}$ and define, 
\begin{align}
    U_0 &:= \prod_{i \in [m]} \prod_{j \in [k]} \exp \lr{\frac{i}{2k^2} X_{a_i} X_{d_i} X_j} \\
    U_1 &:= \prod_{j \in [k]}\exp \lr{\frac{i\pi}{2} \lr{\bigotimes_{i\in[m]} \Pi_i + \lr{1-\frac{1}{k^2}} (1-\Pi_i)} \otimes Z_j}
\end{align}
Then, the unitary witness the above example, and thus also examples $2,3$ is given by $U = U_0 U_1 U_0^\dag$. 

We give rough overview of the intuition here and note that the formal bounds can be verified using LLMs:  Both $U_0$ here is an example of a unitary that is low-degree but high-read, i.e, it is a time evolution of a local Hamiltonian but high interaction hamiltonian. $U_1$ on the other hand, can be approximated under any fixed ancilla state in $\QACZ$. More concretely, $U$ encodes fanout through the block-encoding where each $4$-qubit block $i$ is treated as a logical qubit. Every code state has state has maximally mixed single-qubit marginals which allows it to be Hamming concentrated in any product basis. The layer $L$ commutes with each $\Pi_i$ and therefore does not change the code space. $L'$ no longer satisfies this and is designed to reveal these hidden correlations to product measurements. The unitary \(LULL'\) violates the bounds on $T = [k]$ while $L'LUL$ violates it on $T = \clr{b_i}$.

To conclude, we emphasize that these constructions are not by any means special cases. There are many such constructions, even those that use wide gates (i.e. $\QAC$ but not $\QNC$ layers). Bypassing them is not a matter of simply handling wide-gates or slightly larger blocks. We strongly believe that it is necessary to formulate the correct notion of ``read" to develop any fully black-box composable property for $\QACZ$. Fourier tails or low Pauli degree are not sufficient capture it. For instance, if $\QACZ$ is truly ``low-read", then it should not be able to implement the indexing unitary, $\qram$, which has both, sub-gaussian Fourier tails upon conjugating product measurement, and low \emph{exact} Pauli/Fourier degree. 
\section{Exposition of OAI's localization proof}\label{sec:oaiproof}

Here we present a human version of the OAI proof of $\PARITY \not \in \QACZ$, and derive some consequences that are not present in their manuscript. Recall that their approach propagates a tail bound of the following form,

\begin{equation}\label{eq:inflbound}
    \|\Pi_{T \geq t} U P_S U^\dag \Pi_{T = 0}\| \leq \exp_2\lr{-t^{1-\lambda_d(t,m)}}
\end{equation}
where $U$ is a $m$-qubit unitary. Note, OAI's manuscript does not provide an explicit bound. However, parameterizing the decay the makes the bound apparent and natural to compared to $\ACZ$ tails. The following immediate observations are immediate,  
\begin{enumerate}
    \item  Any $U$ implementing $\FANOUT_t$ attains the maximum $1/2$ by taking $P_S = \kb{+}$ on the control qubit, and requires $\lambda_d(t,m) = 1$, and thus a $\lambda_d(t,m) < 1$ immediately implies a depth $d$, $n$-ancilla $\FANOUT_t$/$\PARITY_t$ lower bound. Due to \cite{gretta2026fourier}, this also rules out approximate regimes for both. 
    \item   Note that the decay $\lambda(m,t,d)$ not depend on $|S|$, nor on $|T|$. This dependence is consistent with  $\FANOUT$ approximation we know to be implementable in $\QACZ$. Furthermore from \cite{gretta2026fourier}, approximating $\FANOUT_t$ by spreading the Hamming weight across a larger subset $T$ is equivalent under $\QACZ$ to $\FANOUT_t$. 
    \item  Our size-independence theorem allows this bound to be independent of the number of ancillae, $m$ and instead only depend on the number of multi-qubit gates. 
\end{enumerate}

For $\QACZ$ circuits $U$, the bound in \cref{eq:inflbound} what OAI refers to as ``Product projection localization". We remark that the ``localization" here happens at a much larger scale that what would typically be consider ``local" for $\QACZ$ (polylogarithmic).  The locality phenomenon here is essentially a ``low"-Pauli degree approximation of the $\Pi_{T\geq t}, \Pi_{T=0}$ matrix element of the evolved $P_S$. However, the degree here can be still be polynomial, it is simply sub-linear in $t$, which is sufficient to bound the matrix element, as discussed  \cite{anshu2023}. Regardless, even with polylogarithmic degree, we remark that locality, by itself, is \emph{not} a strong enough to fully characterize $\QACZ$ as there are unitaries that encode $\FANOUT$ for which this evolved $P_S$ is still polylogarithmic degree.

\subsection{Proof of the tail bound propagation}
First, we show the following direct consequence of \cref{fact:paulipoly} which will be useful. 
\begin{lemma}\label{lem:layerl1}
Let $L$ be any $\QAC$ layer and $P_S = \kb{\veta_S}$ be any product projector on a subset $S$ of qubits. Then the projector $\wh{P} := L P_S L$ can be written as a product polynomial of $L^1$ coefficient sum at most $2^{2|S|}$.  
\end{lemma}
\begin{proof}
For some partitioning of qubits $A_1, A_2 \dots A_m$, $L$ is given by $L = \bigotimes_{i \in [m]} R\id{\th}_{A_i}$, where for a subset $A \subseteq [n]$, define $R\id{\th}_{A} := I - 2\kb{\vth_A}$. For each $i \in [m]$, parition $A_i$ into $X_i := A_i \cap S$ and $Y_i := A_i \setminus S$. Without loss of generality, we may assume that each $X_i \neq \emptyset$ as otherwise the corresponding gate commutes with $P_S$ and cancels. Recall that each gate can be decomposed into, 
\begin{align}
    R\id{\th}_{A_i} &=  (I - \kb{\vth_{Y_i}}) \otimes I_{X_i} + \kb{\vth_{Y_i}} \otimes R\id{\th}_{X_i}.
\end{align}
Therefore, 
\begin{align}
\wh{P_{i}} &:= L \kb{\veta_{X_i}} L^\dag \\
&= R\id{\th}_{A_i} \kb{\veta_{X_i}} R\id{\th}_{A_i} \\
&= (I - \kb{\vth_{Y_i}}) \otimes \kb{\veta_{X_i}} + \kb{\vth_{Y_i}} \otimes \underbrace{R\id{\th}_{X_i}  \kb{\veta_{X_i}} R\id{\th}_{X_i}}_{\kb{\psi_i}_{X_i}},
\end{align}
where $\kb{\psi_i}_{X_i}$ is a rank $1$ reflection on $X_i$. When $|X_i| = 1$, this is already a product polynomial with $L^1$ coefficient sum $< 4$. Otherwise, from \cref{fact:paulipoly} each $\wh{P_i}$ has a product polynomial decomposition with $L^1$ coefficient sum at most $2 + 3^{|X_i|} \le 4^{|X_i|}$. Therefore, by the submultiplicivity of $L^1$ norm under convolution, the total coefficient sum of the polynomial decomposition of $\wh{P} := \prod_{i \in [m]} \wh{P_i}$ is bounded by $\prod_{i \in [m]} 4^{|X_i|} \leq 2^{2|S|}.$ 
\end{proof}

The central argument in the proof consists of propagating a tail bound under composition by one additional $\QACZ$ layer. Once we have this step, one can perform a layer-by-layer induction to complete the proof. 
This propagation is done in the following ``semi-black-box" manner, where the hypothesis assumes the bound for both $L_1 V$ and $V L_2$ (and their inverses) to propagate it for $L_1 V L_2$. Note that $V$ is allowed to be arbitrary and can indeed be a hidden fanout, as long as both $L_1 V$ and $V L_2$ satisfy the tail bound. This is a crucial structure required by any such proof, that was missed by prior works such as \cite{anshu2025computational}. A tail bound simply on $V$ or $L_1 V$ (including their inverses) cannot be propagated with one layer (see \cref{sec:blackbox}). 

%proceeds by approximating the inside of the conjugation with a product projector. 
We isolate this key step of OAI's proof as the below lemma. Note all the $\log$ below are base $2$. The way this proof uses the structure described above is via the duality between Hamming-concentration and Fourier tails under Hadamard conjugations (see \cref{sec:influence}), which is a generalization \cite{gretta2026fourier} of the Fanout-Parity duality \cite{moore1999qac0}. Observe that bounding higher level tails requires weaker approximation \cite{anshu2023}.  OAI's proof performs an induction on the Fourier levels, to then apply \cref{lem:chebyshevnor} using the dual Hamming-concentration bound obtained from the \emph{higher} level tails in order to control the error on the subspace outside of the hamming ball. 

\begin{lemma}[note=OAI's main step, store=oai-main]\label{lem:main}
For $n \geq 8$, let $V$ be any $n$-qubit unitary and $L_1, L_2$ be two $n$-qubit $\QACZ$ layers. 
Let $\mathcal{F}$ be the family of unitaries containing $\clr{L_1 V , V L_2}$ that is closed under inverses and single qubit unitary products. Suppose for all $U \in \mathcal{F}$, and all subsets $S,T$ and $t \geq 2$,
\begin{equation*}\label{eq:inductivehypothesis}
\Vlr{\Pi_{T \geq t} U \Pi_{S = 0} U^\dag \Pi_{T = 0}} \leq \exp_2\lr{-t^{1-\lam(n,t)}} \tag{$\ast$}
\end{equation*}
for any $\lam(n,t) \geq 0$ such that $\lam(n,t) \log t$ is non-increasing in $t \geq 2$ for fixed $n$. 
Then, both $U' \in \clr{L_1 V L_2, L_2 V^\dag L_1}$ also satisfy for all subsets $S,T$ and $t\geq 2$,
\begin{equation*}\label{eq:inductivestep}
\Vlr{\Pi_{T \geq t} U' \Pi_{S = 0} U'^\dag \Pi_{T = 0}} \leq \exp_2\lr{-t^{1-\lam'(n,t)}}
\end{equation*}
where $$\lam'(n,t) = \frac{c \log n}{\log t} \sqrt{\lam(n,t) + \frac{\log \log n}{\log t}},$$
for a constant $c = 8c_0 \leq 48$ where $c_0$ is the constant in \cref{lem:chebyshevnor}.
\end{lemma}
\begin{proof}
Note for any three projectors $\Pi_1$, $\Pi_2$, $\Pi_3$, if $\Pi_1 \Pi_3 = 0$ then $\Vlr{\Pi_1 \Pi_2 \Pi_3} \leq \frac{1}{2}$. As $\Pi_{T \geq t} \Pi_{T = 0} = 0$ the bound is always $\leq 1/2$, so it suffices to only consider $t$ such that $\lam'(t,n) < 1$. 

%This choice for $\lam'(t,n)$ ensures that for a sufficiently large value of $m$, i.e,  $m_* = $use \cref{lem:chebyshevnor}  
Now, observe that this choice for $\lam'(t,n)$ satisfies that for $m > t$, 
\begin{align}
    \frac{\lam'(n,m) \log m}{\lam'(n,t) \log t} &= \sqrt{\frac{\lam(n,m) \log m + \log \log n}{\lam(n,t) \log t + \log \log n}} \sqrt{\frac{\log t}{\log m}} \\
    &\leq \sqrt{\frac{\log t}{\log m}} < 1. 
\end{align}
Then, for any $\delta > 0$ and $m = \lfloor t^{1+\delta} \rfloor$, we have,
\begin{align}
  (m+1)^{1-\lam'(n,m+1)} \geq t^{1+\delta-\lam'(n,t)/\sqrt{1+\delta}} \label{eq:gap}
\end{align}
For any $\delta \geq \lam'(n,t)-\lam'(n,t)^2/8$, \cref{eq:gap} is at $\geq t$. 
Using this gap, will prove this lemma by induction on $t$ in decreasing order of $t$. For a fixed $t$, we prove it for both $L_1 U L_2$ and its inverse and all subsets $S,T$. 

\noindent \textbf{Base case.} When $t > n$ the lemma is trivially true as $\Pi_{T > n} = 0$. 

\noindent \textbf{Inductive step.} Now suppose $t \leq n$ and Eq~\ref{eq:inductivestep} holds for all $t' > t$. 

%$t$ is large enough so that $\lam'(t,n) < 1$. 
$\Pi_{S=0}$ is $\NOR$ of $\clr{\kb{1}_i}_{i \in S}$. Let $q_S$ be the degree $k$ polynomial approximating $\NOR$ on this subset via \cref{lem:chebyshevnor} with parameters $\eps, m$ to be determined later.
We apply the spectral lifting theorem to approximate $\Pi_{S = 0}$ as a polynomial with terms $\clr{\kb{1}_i}_{i \in S}$. Formally, 
\begin{align}
    q_S := \sum_{S' \subseteq S : |S'| \leq k} c_{S'} \prod_{i \in S'} \kb{1}_i
\end{align}
where $k = c_0 \sqrt{m \log (2/\eps)}$ and,
\begin{align}
    \sum_{S' \subseteq S : |S'| \leq k} \vlr{c_{S'}} &\leq \exp_2\lr{k \log(24|S|/m)}. \label{eq:coef}
%    &\leq \exp_{2} \lr{2c_0 \sqrt{m \log(2/\eps)} \log(|S|/m)} 
\end{align}

Then, letting $\gamma := \Vlr{\Pi_{T \geq t} U' \Pi_{S = 0} U'^\dag \Pi_{T = 0}}$,
\begin{align}
  \gamma^2 &=  \Vlr{\Pi_{T \geq t} U' \Pi_{S = 0} U'^\dag \Pi_{T = 0}}^2 = \Vlr{\Pi_{T \geq t} U' \Pi_{S = 0} U^\dag \Pi_{T = 0} U' \Pi_{S = 0} U'^\dag \Pi_{T \geq t}} \\ 
    &= \Vlr{\Pi_{T \geq t} U' \Pi_{S = 0} U'^\dag \Pi_{T = 0} U' \Pi_{S = 0} U'^\dag \Pi_{T \geq t}} \\
    &= \Vlr{\Pi_{T \geq t} U' \left((\Pi_{S = 0} - q_S) + q_S \right)U'^\dag \Pi_{T = 0} U' \Pi_{S = 0} U'^\dag \Pi_{T \geq t}} \\ 
   &\leq \Vlr{\Pi_{T \geq t} U' q_S U'^\dag \Pi_{T = 0} U' \Pi_{S = 0} U'^\dag \Pi_{T \geq t}} + \underbrace{\Vlr{\Pi_{T \geq t} U' (\Pi_{S = 0} - q_S) U'^\dag \Pi_{T = 0} U' \Pi_{S = 0} U'^\dag \Pi_{T \geq t}}}_{\tau}    \\
    &\leq \Vlr{\Pi_{T \geq t}U' q_S U'^\dag \Pi_{T = 0}} \Vlr{\Pi_{T=0} U' \Pi_{S = 0} U'^\dag \Pi_{T \geq t}}  + \tau\\ 
&= \Vlr{\Pi_{T \geq t} U' q_S U'^\dag \Pi_{T = 0}} \gamma + \tau\\
&\leq\sum_{S' \subseteq S: |S'| \leq k}  \vlr{c_{S'}} \cdot \Vlr{\Pi_{T \geq t} U' \kb{\vec{1}_{S'}} U'^\dag \Pi_{T = 0}} \gamma + \tau. \label{eq:pause12}
%&\leq (|S|+1)^k \exp\lr{2k- \frac{t^{1+\lam_{d-1}(n)}}{n^{2\lam_{d-1}(n)}}}\gamma + \delta \label{eq:23435} 
\end{align}

%$\sum_{\chi} q_{\chi} P_{\chi}$ where each $P_{\chi}$ is a product projector. 
Note for $U' \in \clr{L_1 V L_2, L_2 V^\dag L_1} $ that $U' = U L$ for $L \in \clr{L_1, L_2}$ and $U \in \mathcal{F}$. Therefore, for any $S'$, we can write $L \kb{\vec{1}_{S'}} L$ as a product polynomial with bounded L1 coefficient sum according to \cref{lem:layerl1}, and bound each term with product projector guarantee on $U$ to obtain,
\begin{align}
    \Vlr{\Pi_{T \geq t} U' \kb{\vec{1}_{S'}} U'^\dag \Pi_{T = 0}} &= \Vlr{\Pi_{T \geq t} U (L \kb{\vec{1}_{S'}}  L) U^\dag \Pi_{T = 0}} \label{eq:refstart}\\ 
    &\leq \exp_2(2|S'|) \exp_2\lr{-t^{1-\lam(t,n)}} \\
    &\leq \exp_2(2k) \exp_2\lr{-t^{1-\lam(t,n)}}.  \label{eq:refend}
\end{align}
Plugging it back to \cref{eq:pause12} along with \cref{eq:coef} we get, 
\begin{align}
    \gamma^2 &\leq  \exp_2\lr{k\log (24|S|/m) + 2k- t^{1-\lam(t,n)}}\gamma + \tau\\
    &\leq \exp_2\lr{k\log (96|S|/m) - t^{1-\lam(t,n)}}\gamma + \tau.  \label{eq:pausehere}
\end{align}

Next, we bound $\tau$ in terms of $k$ and $\eps$ by considering two cases for the choice of $m$, arising from the degree bound in \cref{lem:chebyshevnor}. With $\delta := \lam'(n,t)-\lam'(n,t)^2/8$, we get the following cases. 

\noindent \textbf{Case 1: $|S| \leq t^{1+\delta}$:} 
Set $m = |S|$,  so that the error guarantees apply everywhere. This gives $k \leq c_0 t^{(1+\delta)/2}\sqrt{\log (2/\eps)}$, and, 
\begin{align}
    \tau &\leq \Vlr{\Pi_{T \geq t} U' (\Pi_{S = 0} - q_S) (\Pi_{S \leq m}} \Vlr{\Pi_{T = 0} U' \Pi_{S = 0} U'^\dag \Pi_{T \geq t}} \leq \eps \gamma. \label{eq:case1} \\
\end{align}

\noindent \textbf{Case 2: $|S| > t^{1+\delta}$:}
We will choose $m = \lfloor t^{1+\delta} \rfloor$ which lets us bound the unnormalized tails of the NOR approximation using the inductive hypothesis on $U'^\dag$. This also gives $k \leq c_0 t^{(1+\delta)/2}\sqrt{\log (2/\eps)}$.

Observe that the operator norm of $q_S$, $\Vlr{q_S}$ is also bounded by \cref{eq:coef}. Then,

\begin{align}
\tau &= \Vlr{\Pi_{T \geq t} U' (\Pi_{S = 0} - q_S) (\Pi_{S \leq m} + \Pi_{S > m}) U^\dag \Pi_{T = 0} U' \Pi_{S = 0} U'^\dag \Pi_{T \geq t}} \\
%&\leq \Vlr{\Pi_{T \geq t} U (\Pi_{S = 0} - q_S) \Pi_{\leq m} U^\dag \Pi_{T = 0} U \Pi_{S = 0} U^\dag \Pi_{T \geq t}} + \Vlr{\Pi_{T \geq t} U  q_S \Pi_{> m} U^\dag \Pi_{T = 0} U \Pi_{S = 0} U^\dag \Pi_{T \geq t}} \\  
&\leq  \Vlr{\Pi_{T \geq t} U' (\Pi_{S = 0} - q_S) \Pi_{\leq m} U'^\dag \Pi_{T = 0}} \Vlr{\Pi_{T = 0} U' \Pi_{S = 0} U'^\dag \Pi_{T \geq t}} \nonumber \\  &\qquad \qquad + \Vlr{\Pi_{T \geq t} U'  q_S \Pi_{> m} U'^\dag \Pi_{T = 0} U' \Pi_{S = 0} U'^\dag \Pi_{T \geq t}}  \\
&= \Vlr{\Pi_{T \geq t} U' (\Pi_{S = 0} - q_S) \Pi_{\leq m} U'^\dag \Pi_{T = 0}} \gamma + \Vlr{\Pi_{T \geq t} U'  q_S \Pi_{> m} U'^\dag \Pi_{T = 0} U' \Pi_{S = 0} U'^\dag \Pi_{T \geq t}}  \\
&\leq \eps \gamma + \Vlr{\Pi_{T \geq t}} \Vlr{q_S} \Vlr{\Pi_{> m} U'^\dag \Pi_{T = 0} U' \Pi_{S = 0}} \Vlr{U'^\dag \Pi_{T \geq t}} \\
&\leq \eps \gamma +  \Vlr{q_S} \Vlr{\Pi_{\geq {m+1}} U'^\dag \Pi_{T = 0} U' \Pi_{S = 0}} \\ 
&\leq \eps \gamma + \exp_2\lr{k\log(24|S|/m)} \exp_2\lr{-(m+1)^{1-\lam'(m+1,n)}} \\
& \leq \eps \gamma + \exp_2\lr{k\log (96n) - t} \label{eq:case2}.
\end{align}
where we used \cref{eq:gap} in the last line. 
\paragraph{Combining.} Thus, both cases are bounded by \cref{eq:case2} for $k \leq c_0 t^{(1+\delta)/2}\sqrt{\log (2/\eps)}$.
Substituting back into \cref{eq:pausehere}, and using $\gamma \leq 1$ gives, 
\begin{align}
    \gamma^2 &\leq \exp_2\lr{k\log(96n) - t^{1-\lam(n,t)}}\gamma + \eps \gamma + \exp_2\lr{k\log(96n) - t}  \\
    &\leq \eps \gamma  + 2 \exp_2\lr{k \log(96n)-t^{1-\lam(n,t)}} 
\end{align}
It suffices to pick $\eps$ so that $\gamma \leq 2 \eps$ and bound the last term by $2\eps^2$, so that completing the square gives $\gamma^2 - \eps \gamma - 2\eps^2 = (\gamma -2\eps)(\gamma + \eps) \leq 0$. We argue the natural choice $\eps = 1/2 \exp_2 \lr{-t^{1-\lam'(n,t)}}$ works. Indeed, recalling $\delta := \lam'(n,t)-\lam'(n,t)^2/8$,  this gives, 
\begin{align}
    k \log(96 n) - t^{1-\lam(n,t)} &\leq c_0 \log(96 n) t^{(1+\delta)/2}\sqrt{\log (2/\eps)} - t^{1-\lam(n,t)} \\
    &\leq  2 c_0 \log(96n) t^{(1-\lam'(n,t) + \delta)/2} -  t^{1-\lam(n,t)} \\
    &\leq -4 t^{1-(\lam'(n,t)-\delta)/2} \\
    &\leq -4 t^{1-\lam'(n,t)^2/16} \leq \log(\eps^2). \label{eq:reffinal}
\end{align}
\end{proof}
Note, OAI's proof obtains a sharper but much less readable $
\lam'(n,t)$ in \cref{lem:main} that stays $o(1)$ at depth $1$ for $\log t \gg \sqrt{\log n \log \log n}$ rather than $\log t \gg (\log n)^{2/3} (\log \log n)^{1/3}$. However, this does not materially affect the final bounds and hence we simplified it in the interest of human readability.

\subsection{Putting it together}
With \cref{lem:main} the main theorem for $\QACZ$ can now be proved via a straightforward layer-by-layer induction. The key is that the resulting $\lam'(n,t)$ at each fixed $d$ depth remains $o(1)$ whenever $n = \poly(t)$, resulting in exponentially decaying tails for every fixed value of $d$. 

\begin{theorem}[note = Product Localization bound, store=oai-qac-thm]\label{thm:mainthm}
For all depth $d \geq 1$ $\QAC$ circuits $U$ on $n > 3$ qubits, for $t > 1$ and all product projectors $P_S$ on subset $S$, 
$$\Vlr{\Pi_{T \geq t} U P_S U^\dag \Pi_{T = 0}} \leq \exp_2\lr{-t^{1-\lambda_d(n,t)}}$$
where  

\[
    \lambda_d(n,t) = \Theta\lr{\lr{\frac{48 \log n}{\log t}}^{2-2^{1-d}}\lr{\frac{1 + \log \log n}{\log t}}^{2^{-d}}}.
\]

\end{theorem}
\begin{proof} It will be convenient to use \cite{rosenthal2021qac0}'s formulation where each intermediate layer has the form in \cref{lem:layerl1} with all single-qubit unitaries moved to the end. We absorb these unitaries into $P_S$ and consider only the multi-qubit layers.  
\paragraph{Base case of $d = 0$} 
For every product projector $P_S = \bigotimes_{i \in S} \kb{\nu_i}$, we will argue, 
\[
    \|\Pi_{T \geq t}P_S\Pi_{T = 0}\| \leq 2^{-t/2}.
\]
Clearly, we can reduce to the case where $S = T$, as any product projector in $S \setminus T$ commutes with $\Pi_{T = 0}$ and by submultiplicivity shrinks the operator norm. Qubits in $T \setminus S$ stay in $\ket{0}$ state, and hence can be ignored. 
%    Without loss of generality, let the $T$-basis $0$ states be the standard $\ket{0}$, and denote the $S$-basis $0$ states by 
Let $\ket{\nu_i} := \alpha_i\ket{0} + \sqrt{1 - \vlr{\alpha_i}^2}\ket{1}$. Then, 
    \begin{equation}\label{eq:basecase}
        \left\|\Pi_{T \geq t}P_S\Pi_{T = 0}\right\|^2 = \left\|\prod_{i} \alpha_i \cdot \Pi_{T \geq t} \bigotimes_{i \in [n]} \left(\alpha_i\ket{0} + \sqrt{1 - \vlr{\alpha_i}^2}\ket{1} \right)\right\|^2.
    \end{equation}
\noindent Let $X$ denote a $\{0,1\}^n$-valued random variable, with the $i$th coordinate being independently $0$ with probability $\alpha_i^2$. Then \cref{eq:basecase} equals $\Pr[X = 0] \cdot \Pr[|X| \geq t]$. Note that $\Pr[X_i = 0]\Pr[X_i = 1] = \alpha_i^2 \left(1 - \alpha_i^2\right) \leq 1/4$.
    \begin{align}
        \Pr[X = 0] \cdot \Pr[|X| \geq t] &\leq \Pr[X = 0] \frac{\E[2^{|X|}]}{2^t}\\
        &\leq 2^{-t} \cdot \prod_i \alpha_i^2 \left(\alpha_i^2 + 2(1 - \alpha_i^2)\right) \\
        &\leq 2^{-t} \cdot \prod_i \alpha_i^2 \left(2 - \alpha_i^2\right) \leq 2^{-t} \leq 2^{-t^{1-\frac{1}{\log t}}}.
    \end{align}
Therefore, $\left\|\Pi_{T \geq t}P_S\Pi_{T = 0}\right\| \leq 2^{-t^{1-\lambda_0(n,t)}}$, where $\lambda_0(n,t) = \frac{1}{\log t}$. 

\paragraph{Inductive step.} 
Now depth $d \geq 1$ circuit can be written as $L_1 V L_2$ where $L_1 V$ and $V L_2$ are depth $d-1$. (For $d = 1$, $V = L_1 = L_2 = L$ where $L$ is the multi-qubit layer, for $d = 2$, $V$ is $I$).
Apply \cref{lem:main} because IH gives us the bounds for $L_1 V$ and $V L_2$ with $\lambda(n,t) = \lambda_{d-1}(n,t)$. Then note the resulting $\lambda_d(n,t) = \lambda'(t,n)$ also satisfies that $\lambda_d(n,t) \log t$ is non-increasing in $t$. 

We get the recurrence, 
\begin{align}
    \lambda_d(n,t) = \frac{c \log n}{\log t} \sqrt{\lam_{d-1}(n,t) + \frac{\log \log n}{\log t}} 
\end{align}
Solving for $t \leq n$ gives, 
\begin{align}
    \lambda_d(n,t) = \Theta\lr{\lr{\frac{c \log n}{\log t}}^{2-2^{1-d}}\lr{\frac{1 + \log \log n}{\log t}}^{2^{-d}}}.
\end{align}
\end{proof}

\section{On Indexing}

For completeness, we will provide the following simple modification to OAI's proof that also extends the same argument to $\QACZ[\qram]$. 
\begin{theorem}
Every depth $d$, $n$-qubit $\QACZ[\qram]$ circuit $U$ satisfies for all subsets $S,T$, product projectors $P_S$ and every $t > 1$,
$$\Vlr{\Pi_{T \geq t} U P_S U^\dag \Pi_{T = 0}} \leq \exp_2\lr{-t^{1-\lambda_d(n,t)}}$$
where  
\[
    \lambda_d(n,t) = \Theta\lr{\lr{\frac{144 \log n}{\log t}}^{2-2^{1-d}}\lr{\frac{1 + \log \log n}{\log t}}^{2^{-d}}}.
\]
\end{theorem}
\begin{proof}
The only place where \cref{lem:main}'s proof uses the structure of $\QACZ$ gates is in the application of \cref{lem:layerl1} from \cref{eq:refstart} to \cref{eq:refend}. 

Let $L$ be any $\QACZ[\qram]$ layer and for each gate $G_j$ in $L$ let $S_j$ be the subset of qubits from $S$ belonging to $G_j$. Expanding an $m$-length ($m+1+\log m$-qubit) $\qram$ unitary into a product projector polynomial in the standard basis results in $1+2m$ terms. Then, if $G_j$ is a $\qram$ gate, $G_j P_{S_j} G_j$ has coefficient sum at most $(2(1+2n)^2)^{|S_j|}$. For a regular $\QACZ$, $G_j P_{S_j} G_j$ contributes coefficient sum $\leq 4^{|S_j|}$  as in \cref{lem:layerl1}.
Consequently, the product projector expansion of $LP_S L^\dag$ has coefficient sum 
at most $\lr{2(1+2n)^2}^{|S|}.$

The same argument as \cref{lem:main} follows with every occurrence of $k\log(96n)$ replaced by $k \log(Cn^3) \leq 3 \log(96n)$. Therefore the same asymptotic bounds carry out with the constant $C$ changed to $24C_0 \leq 144$. 
\end{proof}

\begin{corollary}
$\PARITY \not \in \QACZ[\qram]$ 
\end{corollary}

Therefore, these Fourier tail bounds alone do not provide a separation between $\QACZ$ and Indexing. This also rules out any reductions to $\FANOUT$ using Indexing.  Improving the tail bounds using a NOR-approximation approach likely requires pinning down the additional ``low-read" structure of $\QACZ$ which we briefly mention in \cref{sec:influence}. Identifying such structure is also a promising route for an Indexing lower-bound since the Indexing function also cannot be computed by $\polylog(n)$-read $\ACZ$ circuits. Below we show some \emph{upper bounds} on indexing when the address register is fixed. This also suggests that the typical state-preparation to boolean functions reductions are unlikely to hold for Indexing, since any approach that fixes the $O(\log n)$-qubit address, even to a mixed state, immediate makes the isometry implementable in $\QACZ$.

\subsection{Upper bound for arbitrary fixed addresses}\label{sec:indexupper}

In this section we will refer to circuits for input-dependent state construction. Here, given a family $\clr{\ket{\psi_x}}_{x \in \bin^n}$ of $\ell \leq \poly(n)$ qubit states, we say that $C$ \emph{cleanly} prepares them using $m$ ancillae if, for every $x \in \bin^n$,
$$C \ket{x} \ket{0^{m+\ell}} = \ket{x} \ket{\psi_x} \ket{0^{m}}$$
Here $C$ is considered a $\QACZ$ circuit if it is $O(1)$ depth and $m = \poly(n+\ell)$.

For $0 \leq \eps \leq 1$, we will use notation $\ket{\eps} := \sqrt{\eps} \ket{1} + \sqrt{1-\eps} \ket{0}$, also define, 
\begin{align}
    \Rot_\eps:=  \begin{bmatrix} 
    \sqrt{1-\eps} & \sqrt{\eps} \\  \sqrt{\eps}  & -\sqrt{1-\eps} \end{bmatrix}
\end{align}
For a string $x \in \bin^n$ and integer $t$ we will use shorthand $\ket{x/t}$ for the state  $\ket{ x_1/t,  x_2/t \dots \eps x_n/t}$. 
Note that the map $\ket{e_i} \ket{0^\ell} \mapsto \ket{e_i} \ket{i}$ is in $\QACZ$, however, the map $\ket{i} \ket{0^n} \mapsto \ket{i} \ket{e_i}$ is equivalent to Indexing \cite{gretta2026qac0preparelogarithmicqubitstate}.

We will heavily use the $O(\log n)$-qubit state preparation of \cite{gretta2026qac0preparelogarithmicqubitstate} and the $\QACZ$ state preparation toolkit of \cite{gretta2026polylogarithmicweightdickestatesqac0}. First note these results immediately give the following, 
\begin{corollary}\label{cor:anylogfamily}
For any $n > 0$ and $\ell = O(\log n)$, consider any family of $\ell$-qubit state $\clr{\ket{\phi_i}}_{i \in [n]}$ . Then, there is a $O(1)$-depth, $m=\poly(n)$ ancilla $\QACZ$ circuit, $C$ such that,for all $i \in [n]$,
$C \ket{e_i} \ket{0^{m+\ell}} = \ket{e_i} \ket{\psi_i} \ket{0^m}$
\end{corollary}
\begin{proof}
For each $i$, there is a $\QACZ$ circuit $C_{0i}$ that prepares the $\ell+1$-qubit state  $\frac{1}{\sqrt{2}} \ket{0^{\ell}} \ket{0} + \frac{1}{\sqrt{2}} \ket{\phi_i} \ket{1}$ in $d_0 = O(1)$ depth using $m_0 = \poly(n)$ ancilla From Lemma 4.10 of \cite{gretta2026polylogarithmicweightdickestatesqac0} this also provides circuits $C_{i}$ of depth $d_1 = O(1)$, and $m_1 = \poly(n)$ ancillae for controlled preparation of each $\ket{\psi_i}$. 

Then, $C$ does the following. Let $X = \clr{x_1, x_2 \dots x_n}$, and for each $i \in [n]$, let $A_i, Q_i$ be $m_1$ and $\ell$-qubit registers. Run $C_i$ in parallel on each of these controlled on each $x_i$ as control, $Q_i$ as the targets and $A_i$ as ancillae. Finally, using the limited-fanout Parallel control swap primitive (Corollary 2.3 \cite{gretta2026qac0preparelogarithmicqubitstate}), perform a controlled swap of $Q_i$ and a fresh $\ell$-qubit target register $T$, controlled on $x_i$. 

Hence, on input $\ket{e_i}_X$, this puts the state $\ket{\psi_i}$ on $T$ and returns all $Q_i$ to $0$s. The ancillae $A_i$ are already cleaned up by their respective $C_i$.  
\end{proof}

First note the that the limited-fanout parallel amplification claim in \cite{gretta2026qac0preparelogarithmicqubitstate} also extends to the input-dependent setting.  
\begin{claim}[Input-dependent weak-copy parallel amplification]\label{cl:amp}
Let $n > 0$ and $\ell = \polylog(n)$, and take any family $\clr{\ket{\psi(x)}}_{x \in \bin^n}$ of $\ell$-qubit states. Suppose there exists a $\QACZ$ circuit $C$ with $m = \poly(n)$ ancillae, such that, on every $x \in \bin^n$, 

$$C \ket{x/a}_X \ket{0^{m+\ell}}_{A,Q} = \sqrt{\alpha} \ket{\psi}_Q \ket{\mu(x)}_A \ket{1} + \sqrt{1-\alpha} \ket{\nu(x)}_{Q,A} \ket{0}$$
for some fixed $\alpha = 1/\poly(n)$ and integer $a = \Theta(\alpha^{-1})$ and arbitrary ancilla states $\ket{\mu(x)}, \ket{\nu(x)}$. Then, there's a $O(1)$ depth $m' = \poly(n)$ ancilla $\QACZ$ circuit $C'$ that, on every $x \in \bin^n$, 
$$C' \ket{x}_{X'} \ket{0^{m'+\ell}} = \ket{x}_{X'} \ket{\psi(x)}_{Q'} \ket{\nu'(x)}_{A'}$$
where $\ket{\nu'(x)}$ is an arbitrary ancilla state. 
\end{claim}
\begin{proof}
This follows by the same parallel amplification argument provided in Appendix A of \cite{gretta2026qac0preparelogarithmicqubitstate}. The proof starts by constructing $t = \lfloor \alpha^{-1} \rfloor$ copies of the given state in parallel. To achieve this, on input $\ket{x}_{X'}$, we first apply the Poor man's fanout primitive of \cite{gretta2026fourier}  which provides the map $\ket{b} \ket{0^{a}} \mapsto \ket{b} \ket{b/a}^{\tens t}$ for any $a$, $b \in \bin$ and $t = \Theta(a)$. This is applied to each input copy in parallel to obtain $t$  copies $\ket{\alpha \cdot x}$. Then, we proceed according to the same construction as \cite{gretta2026qac0preparelogarithmicqubitstate} which only uses $C$ as a black-box and does not depend on $x$ or touch the $X'$ register. 
\end{proof}

We will also find the following claim useful, which extends the control-preparation map of \cite{gretta2026polylogarithmicweightdickestatesqac0}. 
\begin{lemma}[Input-dependent controlled preparation]\label{lem:ctrlstate}
For any $n$ and $\ell < \poly(n)$, let $\clr{\ket{\phi_x}}_{x \in \bin^n}$ be a family of $\ell$-qubit states. Suppose that the family, 
$$\clr{\ket{\eta_x} := \frac{\ket{\phi_{0^n}}\ket{0} + \ket{\phi_x}\ket{1}}{\sqrt{2}}}_{x \in \bin^n}$$
is preparable in $\QACZ$. Then, there exists a $\QACZ$ circuit $C$ using $m = \poly(n+\ell)$ ancillae, such that, for all $x \in \bin^n$ and $b \in \bin$, 
\begin{align}
    C \ket{x} \ket{b} \ket{0^{m+\ell}}  = \ket{x} \ket{b} \ket{\phi_{bx}} \ket{0^m}
\end{align}
where $bx = 0^n$ if $b = 0$ and $bx = x$ otherwise.  
\end{lemma}
\begin{proof}
Let $C_0$ be the circuit for preparing the family $\clr{\ket{\phi_x}}_{x \in \bin^n}$ on target register $T$ using ancillae $A$.  Let  $R_{x} = (I - 2\kb{\eta_x})$ and $R_{bx} = (I - 2 \kb{b} \otimes \kb{\eta}_x)$. 
Then, observe that, 
\begin{align}
    C_0 (I - 2\kb{1}_q \otimes \kb{0}_{T,A}) C_0^\dag  &=   C_0 \lr{\sum_{x,b} \kb{x,b}_{X,y} - 2\kb{1}_y \otimes \kb{0}_{T,A}} C_0^\dag  \\
    &= \sum_{x,b} \kb{x,b}_{X,y} \otimes (I - 2 b \kb{\eta_x}_T)
\end{align}
where the identity terms are implicit. This effectively implements $R_{bx}$.

Start by preparing the state $\ket{x}_X \ket{b}_y \ket{\phi_0}_T \ket{0}_q \ket{0^m_0}_A$ using a fresh $n$-qubit register $X'$ to input to $C_0$ and $H_q$. Then apply $R_{bx}$ as above. Finally apply a $\cnot(y,q)$ followed by $Z_y$. 
Observe,  $R_x \ket{\phi_0} \ket{0}_q =  - \ket{\phi_x} \ket{1}_q$. Therefore, this correctly outputs $\ket{\phi_x}$ on $T$ when $b = 1$ and $\ket{\phi_0}$ otherwise.
\end{proof}

Now define $\qram$ to be the unitary map implementing the $\idx$ function, i.e., $\qram \ket{i}_Y \ket{x}_X \ket{b}_t \mapsto  \ket{i}_Y \ket{x}_X \ket{b \oplus x_i}_t$. 
\begin{lemma}[Clean preparation of indexing phase family]\label{lem:indexstate}
   For any $n = 2^\ell$, and $\ell$-qubit state $\ket{\eta} = \sum_{i \in [n]} c_i \ket{i}$ let for $x \in \bin^n$, 
   $$\ket{\eta_x} := \sum_{i \in [n]} c_i \ket{i} (\ket{0} + (-1)^{x_i} \ket{1})$$ 
   Then, the family $\clr{\ket{\eta_x}}$ can be cleanly prepared in $\QACZ$.  
\end{lemma}
\begin{proof}
First we will describe a $\QACZ$ circuit for preparing $\ket{\eta_x}$ on a weak copy input, in accordance with \cref{cl:amp}. This suffices for a dirty-preparation of $\clr{\ket{\eta_x}}_x$, whose clean-up we will describe after. 
\paragraph{Weak preparation of $\ket{\psi(x)}$} 
We will describe a circuit $C_1$ that, on input $\ket{x/(2n)}_Y$ prepares a flagged branch containing $\ket{\eta_x}$ with amplitude at least $\sqrt{\alpha}$ for $\alpha \geq 1/(12n)$. We will use the same strategy as \cite{gretta2026qac0preparelogarithmicqubitstate} to first prepare the one-hot encoding and then mark the good branch and a similar clean-up argument. The key is that the squared amplitudes of each $i$-dependent branch in $\ket{\eta_x}$ do not depend on $x$. Let $Z$ be a new $n$-qubit register and $T,q$ be a $\ell+1$-qubit registers. 

\begin{enumerate}
    \item Set so that $1-2p = \sqrt{1-1/(2n)}$ and apply $p$ $\Rot_{p}^{\tens 2n}$ on the $Y,Z$ registers to obtain,
    \begin{align}
        \ket{\varphi_0(x)}_{YZ} &:= \Rot_p^{\tens 2n} \ket{x/a}_Y \ket{0^n}_{Z} \\
        &= \bigotimes_i (\sqrt{1-p} \ket{0} + (-1)^{x_i} \sqrt{p} \ket{1}) \otimes \ket{p}^{\tens n} 
    \end{align}
    \item Letting $\alpha := p (1-p)^{2n-1}$ Observe that for each $\ket{e_j}$ with $j \in [2n]$, 
    \begin{align}
       \braket{e_j | \varphi(x)} &= \begin{cases}
            \sqrt{\alpha} &\quad j \in [n] \\
            (-1)^{x_{j-n}} \sqrt{\alpha} &\quad \text{otherwise}
        \end{cases} 
    \end{align}
    Then, apply the map $\ket{e_j} \ket{0^{\ell+1}} \mapsto \ket{e_j}\ket{j}$ which is in $\QACZ$ (Fact 3.12 \cite{gretta2026polylogarithmicweightdickestatesqac0}) on the register $T$ to obtain, 
    \begin{align}
        \ket{\varphi_1(x)} &:= \sum_{j \in [2n]} \braket{e_j | \varphi(x)} \cdot  \ket{e_j}_{Y,Z} \ket{j}_T + \ket{\perp}_{YZT}  \\
        &= \sum_{j \in [n]} \sqrt{\alpha} \lr{\ket{e_j} \ket{0j} + (-1)^{x_j} \ket{e_{j+n}} \ket{1j}} + \ket{\perp_x}_{YZT}
    \end{align}
    where $\braket{e_j | \perp} = 0$ for all $j$. 
    \item Define, 
    \begin{align}
          \ket{W_{\eta}} := \frac{1}{\sqrt{2}} \sum_{j\in[n]} c_i^* (\ket{e_j} + \ket{e_{n+j}})
    \end{align}
    And observe that, 
    \begin{align}
        \bra{W_{\eta}} \cdot \ket{\varphi_1(x)} &= \frac{\sqrt{\alpha}}{\sqrt{2}} \sum_{j} c_j (\ket{0j} + (-1)^{x_j} \ket{1j}) \\
        &= \sqrt{\alpha} \ket{\eta_x}_T
    \end{align}
   Let $R := (I - 2\kb{W_{\eta}}_{YZ} \otimes \kb{-}_q)$. Using \cite{gretta2026polylogarithmicweightdickestatesqac0} $R$ can be implemented in $\QACZ$ cleanly. Apply $R$, so that the $\ket{W_{\eta}}$ component is marked, giving,  
    \begin{align}
        \ket{\varphi_2(x)}_{YZTq} &:= R \ket{\varphi_1(x)} \ket{0}_q \\
        &= \sqrt{\alpha} \ket{W_{\eta}}_{YZ} \ket{\eta_z}_T \ket{1}_q  + \ket{\perp'_x}_{YZT} \ket{0}_q
    \end{align}
\end{enumerate}
Then, applying \cref{cl:amp}, we obtain a circuit $C_1$ using $m_1 = \poly(n)$ ancillae, that on input $x \in \bin^n$, produces, 
\begin{align}
    C_1 \ket{x}_X\ket{0^{m_1}} = \ket{x} \ket{\eta_x} \ket{\nu(x)}
\end{align}
for some arbitrary ancilla state $\ket{\nu(x)}$. Next we will describe the clean up and incorporation of $b$.
\paragraph{Clean-up steps} For clean-up we will use a similar argument to \cite{gretta2026qac0preparelogarithmicqubitstate}. Note, 
\begin{align}
    \ket{\eta_x} = \frac{1}{\sqrt{2}} \ket{\eta}_T \ket{0}_q + \frac{1}{\sqrt{2}} \sum_{i} c_i (-1)^{x_i}  \ket{i}_T \ket{1}_q
\end{align}
Applying exact amplitude amplification to amplify the $\ket{\eta}_Y$ branch of $C_1$'s output, gives us a circuit for the family $\clr{ \ket{\eta} \ket{\nu(x)}}_{x}$. Furthermore, since $\ket{\eta}$ can be cleanly prepared in $\QACZ$, this also gives us a circuit $C_2$ for cleanly preparing the family $\clr{\ket{\nu(x)}}$. Finally, running $C_2$ on the register $A$, along with fresh ancillae, uncomputes it to obtain a circuit $C'_{\eta}$ that cleanly prepares the family $\clr{\ket{\eta_x}}_x$. 

\end{proof}

\begin{corollary}[note=Indexing with fixed pure address, restate=IndexingMain]\label{cor:indexpure}
For any $n = 2^\ell$, and $\ell$-qubit state $\ket{\eta}$, there's a $\QACZ$ circuit $C_{\eta}$ using $m = \poly(n)$ ancilla that cleanly implements $\qram$ with address state $\ket{\eta}$, i.e. on every $n+1$ qubit state $\ket{\psi}$, 
$$C_{\eta} \ket{\psi} \ket{0^{m+\ell}} \mapsto (\qram \ket{\psi}_{X,t} \ket{\eta}_Y) \ket{0^{m}}$$
\end{corollary}
\begin{proof}
This follows by applying \cref{lem:ctrlstate} to \cref{lem:indexstate}.
\end{proof}

Now we show that even in the case of a mixed address state, we can implement this indexing isometry in $\QACZ$ as long as it is fixed. 

\begin{lemma}[Indexing isometry with fixed address]
For any $n = 2^\ell$,  and $\ell$-qubit state $\rho$, there's a $\QACZ$ circuit $C$ using $m = \poly(n)$ ancillae that implements the channel $\qram$ channel with address $\rho$, i.e., on every $n+1$ qubit state $\sigma_{Xt}$,  
$\tr_{A} C \sigma_{Xt} \otimes \kb{0^{m+\ell}}_{QA} C^\dag = \qram \sigma_{Xt} \otimes \rho_Q  \qram$ 

Furthermore, the computation clean upto purification, i.e. for any purification $\ket{\eta}_{QQ'}$ of $\rho$ using another $\ell$-qubit register $Q'$, there is a circuit $C$ such that for all $n+1$-qubit states $\ket{\psi}_{Xt}$, 
$$C \ket{\psi} \ket{0^m} = (\qram_{X,Q,t} \ket{\psi}_{Xt} \ket{\eta}_{QQ'}) \ket{0^{m-2\ell}}$$
\end{lemma}
\begin{proof}
It suffices to prove the second part for all inputs $x,b \in \bin^n$.  
For the purification of $\rho$, using an additional $\ell$-qubit register $T'$ and decompose the purified state $\ket{\eta}_{TT'}$ as, 
\begin{align}
    \ket{\eta}_{TT'} = \sum_{i} c_i \ket{i} \ket{\chi_i}
\end{align}
Now, follow the same preparation as the pure state lemma, but instead in step 2, also prepare $\ket{\chi_i}$ controlled on each $i$, which can be done due to \cref{cor:anylogfamily}. The state after step 3 now has the form, 
\begin{align}
    \ket{\varphi_2(x)}_{YZTT'q} &= \sqrt{\alpha} \ket{W_{\eta}} \ket{\eta_x}_{TT'} \ket{1}_q + \ket{\perp'_x}_{YZTT'} \ket{0}_q
\end{align}
for,
\begin{align}
    \ket{\eta_x}_{TT'} = \sum_{i} c_i \ket{i} \ket{\chi_i} \lr{\ket{0} + (-1)^{x_i} \ket{1}}
\end{align}
By the rest of the argument in \cref{lem:indexstate}, this provides a clean computation circuit for the family $\clr{\ket{\eta_x}}$. 

Finally, the dependence on $b$ is incorporated by applying \cref{lem:ctrlstate}. 
\end{proof}

\section{Future Work}

Several puzzling questions about $\QAC$ remain open. The foremost of which is the significant gap between the lower bound $\Omega(\log \log \log n)$ and the upper bound $O(\log n / \log \log n)$ of \cite{rosenthal2021qac0}. Many believe that the upper bound is asymptotically tight. A more uncertain question is what the tight QLMN should be, since several tail bounds are compatible with the same lower bound. We conjecture that it should follow analogously to the tight classical LMN \cite{tal2017fourierac0}.

\begin{conjecture}[Tight QLMN and Fanout decay]
Let $U$ be a $\QAC$ circuit with size $s$ and depth $d$ then

\[\Vlr{\Pi_{T \geq t} U P_S U^\dag \Pi_{T = 0}} \lesssim \exp_2\lr{\frac{-t}{\log^{O(d)} s}}.\]

and hence for any $f$ implemented with $U$,

\[ W^{\geq k}[f] \lesssim \exp_2\lr{\frac{-k}{\log^{O(d)} s}}.\]

\end{conjecture}
Proving this conjecture via the NOR-approximation route is likely to require additional structure (see \cref{sec:blackbox}). However, a weaker version, but still much stronger than OAI's bound, appears to be within reach. This is because, the dependence on $k$ in OAI's decay loss is simply an artifact of the particular scalar induction used by them, and not an inherent barrier in the general strategy. 
\begin{conjecture}[Weaker QLMN and Fanout decay]
Let $U$ be a $\QAC$ circuit with size $s$ and depth $d$ then for some nonnegative and monotonically increasing function $f$,

\[\Vlr{\Pi_{T \geq t} U P_S U^\dag \Pi_{T = 0}} \lesssim \exp_2\lr{\frac{-t}{\log^{f(d)} s}}.\]

and hence for any $f$ implemented with $U$,

\[ W^{\geq k}[f] \lesssim \exp_2\lr{\frac{-k}{\log^{f(d)} s}}.\]

\end{conjecture}

\paragraph{Indexing.} Another unresolved question is the role of indexing ($\mathsf{QRAM}$). Though we know that $\QACZ[\mathsf{QRAM}]$ cannot compute $\PARITY$, due to the looseness of the lower bound it is still possible that an $o(\log n / \log \log n )$ depth $\QAC[\qram]$ circuit can compute Parity and we have no evidence to the contrary. 

Indexing is an interesting target for a lower bound, being trivial classically but seemingly difficult quantum. As indexing is a low-degree gate, we believe new techniques that correctly formulate the notion of ``read" will be needed to rule it out in $\QACZ$. In addition to the upper bounds that we show in \cref{sec:indexupper}, there are several other cases in which restricting  or encoding the input subspace of $\qram$ allows the resulting isometry to be implementable in $\QACZ$. We therefore believe that $\qram$ cannot provide additional power for \emph{state preparation} tasks for $\QACZ$. Note, this is still consistent with our beliefs that the full Indexing map is cannot be implemented in $\QACZ$ due to its ``low-read" properties.  

\begin{conjecture}[Indexing not in $\QACZ$ and does not help $\QACZ$]
  (A)  $\mathsf{QRAM} \not \in \QACZ$ but
  (B) any $n$-qubit state $\ket{\psi}$ preparable by a $O(1)$-depth $\poly(n)$ ancilla  $\QACZ[\qram]$ circuit $C$ can be approximated by a $O(1)$-depth $\poly(n)$ ancilla $\QACZ$ circuit to $1-o(1)$ fidelity. 
\end{conjecture}

We conclude by recommending to the reader and their LLMs the \lstinline{\Cat} command from \lstinline{tikz} package (which we discovered from \cite{rosenthal2021qac0}) to correctly render the notation for $\ket{\Cat_n}$. 
%\input{read}

%\malvika{Should we move the product localization proof to appendix lmao}

%\luke{We should have something else that lets people look at the title and think that there is an explanation of the OAI proof here}

\bibliographystyle{alpha}
\bibliography{main}

\appendix
\section{Implications of \texorpdfstring{$\PARITY \not \in \QACZ$}{Parity not in QAC0} from prior works}\label{sec:priorconseq}

\paragraph{Complexity class separations}

\begingroup
\small
\setlength{\tabcolsep}{6pt}
\setlength{\arrayrulewidth}{0.3pt}
\setlength{\extrarowheight}{2pt}
\renewcommand{\arraystretch}{1.15}
\begin{longtable}{|>{\raggedright\arraybackslash}p{.35\linewidth}|
                    >{\raggedright\arraybackslash}p{\dimexpr.65\linewidth-4\tabcolsep-3\arrayrulewidth\relax}|}
\caption{Consequences of \cref{thm:mainthm} for $\mathsf{QAC}^0$ circuits. For Boolean decision problems,
$\mathsf{BQAC}^0$ denotes bounded-error computation on one copy of the input. Note all of the $\QACZ$ lower-bounds also hold under the presence of arbitrarily large advice due to our result.}
\label{tab:qacconsq}\\
\hline
\textbf{Consequence} & \textbf{Quick proof / citations}\\
\hline
\endfirsthead
\hline
\textbf{Consequence} & \textbf{Quick proof / citations}\\
\hline
\endhead
\hline
\endfoot

$\mathsf{ACC}^0\not\subseteq\mathsf{BQAC}^0$ and
$\mathsf{TC}^0\not\subseteq\mathsf{BQAC}^0$. &
Parity belongs to $\mathsf{AC}^0[2]\subseteq\mathsf{ACC}^0\subseteq\mathsf{TC}^0$.
Bounded-error parity would yield exact parity by \cite{grier2026tc0}. \\[7pt]

$\mathsf{AC}^0[p] \nsubseteq \mathsf{BQAC}^0$ and $\mathsf{BQAC}^0  \nsubseteq \mathsf{AC}^0[p] $.
&
The symmetric-function bound below excludes $\mathsf{MOD}_p$ from
$\mathsf{BQAC}^0$, since it changes value within $O(p)$ of weight $n/2$.
$\mathsf{BQAC}^0 \not \subseteq \ACZ[p]$, via \cite[Thm.~24]{grier2026tc0}. \\[7pt]

Including either a coherent $\mathsf{MOD}_q$ gate (fixed $q\ge2$) or reversible
threshold gates strictly increases the power of $\mathsf{QAC}^0$. &
Coherent $\mathsf{MOD}_q$ gives exact fanout
\cite[Prop.~3.1 and Thm.~4.6]{green2002acc}.
Threshold gates give exact parity \cite[Cor.~9]{grier2026tc0}
and high-fidelity fanout \cite[Thm.~1]{grier2024threshold}. \\[7pt]

For every fixed $0<\delta\le1$,
$\sum_{|S|\ge\lceil n^\delta\rceil}\widehat f_{C_n}(S)^2$
is negligible in $n$. &
Inverse-polynomial Fourier mass at degrees at least $t$ yields exact
fanout on $t$ targets. Take $t=\lceil n^\delta\rceil$
\cite[Cors.~1.2 and 4.4]{gretta2026fourier}. \\[7pt]

If a symmetric $f_n$ changes value between weights $i,i+1$ with
$\min\{i+1,n-i\}\ge n^\delta$, no circuit family achieves
worst-case advantage $(\log n)^{-\gamma}$ for fixed $\delta,\gamma>0$. &
Fixing input bits places the transition at the middle of a restricted
cube. The resulting Fourier lower bound implies exact fanout
(\cite[Thm.~16 and Cors.~2--3]{xu2026fanoutcomplexitysymmetricboolean}
,
\cite[Cor.~4.4]{gretta2026fourier}). For strict majority, see
\cite[Cor.~4.7]{gretta2026fourier}. \\[7pt]

For fixed $\delta>0$, no circuit family computes strict majority with
uniform-average error at most $\tfrac12 n^{-\delta}$ at all sufficiently
large input lengths. &
This error bound gives correlation at least $1-n^{-\delta}$ with majority.
Majority's Fourier tail then forces inverse-polynomial high-degree mass
in $f_{C_n}$ \cite[Cor.~4.6]{gretta2026fourier}. \\[7pt]

Every prepared $n$-qubit marginal $\rho$ has negligible felinity
$\mathcal F_n(\rho)=2\sum_y p_y p_{\bar y}$, where $p_y=\langle y|\rho|y\rangle$. &
Inverse-polynomial felinity implies inverse-polynomial parity correlation
and hence exact fanout \cite[Lem.~4.9 and Cor.~4.10]{gretta2026fourier}. \\[7pt]

Weak nekomata are not preparable since $\max_y\min\{p_y,p_{\bar y}\}$ is negligible.
For every prepared marginal, the squared GHZ fidelity is at most
$\tfrac12+\operatorname{negl}(n)$. &
For each $y$, $4p_y p_{\bar y}\le\mathcal F_n(\rho)$
\cite[Thm.~1.3(2)]{gretta2026fourier}. Positivity of $\rho$ bounds the
squared GHZ fidelity by $\tfrac12+\sqrt{p_{0^n}p_{1^n}}$. \\[7pt]

For $n^\delta\le k\le n/2$ and fixed $\delta>0$, the trace distance
from any prepared marginal to $|D_k^n\rangle$ exceeds $1/(80k)$. &
At distance at most $1/(80k)$, tests on $\lfloor k/\log k\rfloor$
disjoint blocks produce a marginal with inverse-polynomial felinity
\cite[Lem.~4.13 and Thm.~4.14]{gretta2026fourier}. \\[7pt]

For $n=\lceil\log_2 q\rceil$, coherent $\mathsf{QFT}_q$ cannot attain
inverse-polynomial worst-case squared fidelity on the valid input subspace. &
Such fidelity yields complementary frequency branches with inverse-polynomial
felinity, which implies exact fanout \cite[Thm.~1.1]{gretta2026shor}. \\[7pt]
\end{longtable}
\endgroup

\end{document}